\documentclass[3p,11pt]{elsarticle}

\usepackage[T1]{fontenc}
\usepackage{graphicx}
\usepackage{orcidlink}
\def\orcidID#1{\orcidlink{#1}}
\usepackage{xspace}
\usepackage{amsmath}
\usepackage{amsthm}
\usepackage{subcaption}
\usepackage[capitalize]{cleveref}
\usepackage{tcolorbox}
\usepackage{amssymb}
\usepackage{complexity}
\usepackage{algorithm}
\usepackage{algpseudocode}
\usepackage{array}
\usepackage{enumitem}
\usetikzlibrary{shapes.geometric}

\newtheorem{thm}{Theorem}
\newtheorem{lem}[thm]{Lemma}
\newtheorem{definition}[thm]{Definition}
\newtheorem{corollary}[thm]{Corollary}
\newdefinition{rmk}{Remark}
\newdefinition{claim}[rmk]{Claim}
\newtheorem{observation}{Observation}
\crefname{thm}{Theorem}{Theorems}
\Crefname{thm}{Theorem}{Theorems}
\crefname{section}{Section}{Sections}
\Crefname{section}{Section}{Sections}
\crefname{subsection}{Section}{Sections}
\Crefname{subsection}{Section}{Sections}

\newcommand{\defproblem}[3]{
  \begin{tcolorbox}%
    \hspace{0ex}\hspace*{-2.8ex}
    \begin{minipage}{0.99\textwidth}
      \vspace{0ex}\vspace*{-1ex}
      \begin{tabular}{@{}l@{~~}p{0.9\textwidth}@{}}
        {\sf\bfseries\color{gray} Problem:} & #1\\[.1ex]
        {\sf\bfseries\color{gray} Input:} & #2\\[.1ex]
        {\sf\bfseries\color{gray} Question:} & #3
      \end{tabular}
    \end{minipage}
  \end{tcolorbox}
}

\newcommand{\set}[1]{\{ #1 \}}

\newcommand{\SigmaTwoP}{\ensuremath{\ComplexityFont{\Sigma}_\ComplexityFont{2}^{\P}}\xspace}

\newcommand{\TwoCC}{\textsc{2-Clique-Coloring}\xspace}
\newcommand{\MCBC}{\textsc{Minimum Clique Bicoloring}\xspace} 
\newcommand{\SetCover}{\textsc{Set Cover}\xspace}
\newcommand{\VC}{\textsc{Vertex Cover}\xspace}
\newcommand{\QSATTwo}{\textsc{QSAT$_2$}\xspace}

\newcommand{\edg}{{\mathtt{edge}}}

\newcommand{\clq}{{\mathtt{clique}}}
\newcommand{\mxml}{{\mathtt{maximal}}}
\newcommand{\mclq}{{\mathtt{MaximalClique}}}

\newcommand{\paramstyle}[1]{\text{\sf #1}}

\newcommand{\cw}{\paramstyle{cw}}
\newcommand{\mw}{\paramstyle{mw}}

\newcommand{\WTwo}{$\mathsf{W}[2]$}

\begin{document}
\begin{frontmatter}

\title{Minimum Clique Bicoloring\tnoteref{grants}}

\tnotetext[grants]{This work was partially supported
  by JSPS KAKENHI Grant Numbers JP22H00513,
  JP24H00697,
  JP24K02898,
  JP25K03076,
  JP25K03077,
  JP26KJ1299,
  JP26K23808,
  by JST CRONOS, Grant Number JPMJCS24K2, and
  by JST SPRING, Grant Number JPMJSP2125.}

\tnotetext[iwoca]{An extended abstract of this paper appeared in \cite{IWOCA2026}.}

\author[nagoya-u]{Shunsuke Hamada\orcidID{0009-0006-8928-2594}}
\ead{hamada.shunsuke.z9@s.mail.nagoya-u.ac.jp}

\author[nagoya-u,jsps-fellow]{Yuto Okada\orcidID{0000-0002-1156-0383}}
\ead{research@yutookada.com}

\author[nagoya-u]{Hirotaka Ono\orcidID{0000-0003-0845-3947}}
\ead{ono@nagoya-u.jp}

\author[nagoya-u]{Yota Otachi\orcidID{0000-0002-0087-853X}\fnref{isct}}
\ead{otachi@comp.isct.ac.jp}

\affiliation[nagoya-u]{organization={Nagoya University},
            city={Nagoya},
            country={Japan}}
\affiliation[jsps-fellow]{JSPS Research Fellow}
\fntext[isct]{The last author is now at Institute of Science Tokyo, Tokyo, Japan.}

\begin{abstract}
     Clique coloring of a graph is a relaxation of proper vertex coloring that requires every maximal clique to contain at least two distinct colors. 
     In this paper, we introduce and study an optimization variant called \textsc{Minimum Clique Bicoloring}, which restricts the available colors to white and black and asks to minimize the number of black-colored vertices, and can be viewed as a coloring-type counterpart of the classical minimum clique transversal problem.
 We show that \MCBC is \SigmaTwoP-hard even on weakly chordal graphs, 
     and \NP-complete on cubic planar graphs, on planar comparability graphs, and on $k$-sun-free chordal graphs for every fixed $k \ge 4$. 
     On split graphs, we further relate \MCBC to the minimum clique transversal problem by showing that any polynomial-time algorithm for the latter yields one for \MCBC.
     Regarding parameterized complexity, we also show that the problem is \WTwo-hard when parameterized by the number of black vertices $k$, but fixed-parameter tractable (\FPT) with respect to clique-width. 
     Furthermore, we present a polynomial-time algorithm for \MCBC on totally unimodular graphs, and, as consequences of our structural and parameterized results, we obtain polynomial-time solvability on several further well-studied graph classes. Finally, we give an exact exponential algorithm running in $O^*(2^{n})$ time, which improves on a straightforward $O^*((2 \cdot 3^{1/3})^{n})$ approach based on maximal-clique enumeration, where $n$ is the number of vertices.
     These results nearly pinpoint the boundary between polynomial-time solvability and intractability of \MCBC on standard graph classes; the remaining main gap concerns strongly chordal graphs.
\end{abstract}

\begin{keyword}
Clique coloring \sep Clique transversal \sep Chordal graphs

\end{keyword}

\end{frontmatter}

\section{Introduction}
Clique coloring assigns colors to the vertices of a graph so that no maximal clique is monochromatic: every maximal clique must contain at least two distinct colors. This notion relaxes the familiar concept of a proper vertex coloring, in which adjacent vertices receive different colors~\cite{DBLP:journals/siamdm/BacsoGGPS04}. Consequently, every proper vertex coloring is a clique coloring, but the converse need not hold. For example, the triangle is $2$-clique-colorable while its chromatic number is 3. In triangle-free graphs, the two notions coincide.

When an unlimited number of colors is available, both proper vertex coloring and clique coloring are trivial, and the combinatorial interest lies in minimizing the number of colors. The minimum number of colors that permits a proper vertex coloring of a given graph is its \emph{chromatic number}, while the minimum number that permits a clique coloring is called the \emph{clique chromatic number}. Because clique coloring is a weakening of the proper constraint, the clique chromatic number can be significantly smaller than the chromatic number for many graphs, which motivates both structural and algorithmic study.

Clique coloring is not only of theoretical interest; it arises in a range of applications. Examples include redundancy and replica placement in data centers, shift and duty scheduling, combinatorial test design, and key distribution in cryptographic systems (e.g., \cite{DBLP:journals/dm/BonomoMS17}). Concretely, when edges encode pairwise failure correlation among system nodes, a maximal clique often indicates a group of nodes that are likely to fail together. Requiring that each maximal clique contain at least one diversified node, for instance, a node holding a replica or running a different configuration, prevents domain-wide simultaneous failure. Clique-coloring constraints naturally capture such requirements, and minimizing the number of diversified nodes is a practical optimization objective. Moreover, similar clique-based conflict structures also arise in resource allocation problems in communication networks. In particular, interference coordination in wireless and cellular networks has been studied by modeling resource allocation problems as proper coloring or clique-coloring-type problems on conflict graphs~\cite{DBLP:journals/monet/Necker09}.

From a complexity-theoretic perspective, the decision problem ``given a graph $G$ and an integer $k$, does $G$ admit a $k$-clique coloring?'' is known to be hard in the second level of the polynomial hierarchy; in particular, the problem is \SigmaTwoP-complete, and this hardness holds even for $k = 2$~\cite{DBLP:journals/tcs/Marx11}. At the same time, theoretical and empirical results show that the clique chromatic number is small on many major graph classes. For instance, several well-studied subclasses of perfect graphs, including bipartite graphs, cographs, and various $P_4$-free classes, have clique chromatic number 2 or 3~\cite{DBLP:journals/siamdm/BacsoGGPS04,DBLP:journals/jgt/Defossez06,DBLP:journals/jct/DuffusKT91,DBLP:journals/jct/DuffusSSW91,DBLP:journals/dm/GravierHM03}.
For the random geometric graph on 
$n$ points chosen uniformly at random in the unit square, where two vertices are adjacent if their Euclidean distance is at most $r$, the clique chromatic number is two with high probability in a sparse regime (e.g., $nr^2\to \infty$ and $r=o(n^{-1/4})$) and also in a dense regime (e.g., $r=\Omega(\sqrt{\log n})$)~\cite{DBLP:journals/rsa/McDiarmidMP19}. 
This contrast between worst-case intractability and small values on broad families motivates refined structural investigations and tailored algorithms.

There is also a close connection to hypergraph problems such as hypergraph coloring and transversal (hitting set) problems~\cite{DBLP:books/daglib/berge,DBLP:journals/corr/abs-2106-13733}. If the maximal cliques of a graph are regarded as the hyperedges of a hypergraph, then a clique coloring of the graph is exactly a vertex coloring of that hypergraph. Likewise, a \emph{clique transversal} is simply a set of vertices that intersects every maximal clique, that is, a vertex set hitting all hyperedges in this hypergraph view. A practical distinction is that hyperedges are explicitly present in the hypergraph setting, whereas maximal cliques are defined only implicitly when starting from a graph; this difference affects both algorithm design and complexity. Nevertheless, the abundant work on $2$-colorability and on minimum transversals in hypergraphs highlights the particular interest of the threshold two and of covering all maximal cliques.

In this paper, we introduce and study the following natural optimization variant under the promise that the input graph is $2$-clique-colorable. We restrict colors to two, white and black, and take white as the default color, that is, initially every vertex is white. Given a $2$-clique-colorable graph $G$ and a nonnegative integer $k$, we ask whether there exists a clique coloring of $G$ in which at most $k$ vertices are colored black. 
We refer to this decision problem as \MCBC.
This may be viewed as a coloring-type counterpart of the minimum clique transversal problem: instead of selecting a set that explicitly hits all maximal cliques, we require every maximal clique to contain both colors and minimize the number of vertices that deviate from the default color. This formulation models, for example, the task of minimizing the number of replicas to deploy in a data center application, where replication incurs costs. 
The problem is therefore a natural combinatorial optimization within the class of $2$-clique-colorable graphs; our goal is to determine its computational complexity and to identify structural graph properties that admit efficient algorithms.

\subsection{Related work}
Our study lies at the intersection of two classical lines of research.
One is the study of minimum transversals in hypergraphs, in particular, the minimum maximal clique transversal problem as a special case. The other is the clique coloring problem. We first review related work on clique transversals and then discuss clique coloring.

The minimum transversal problem in hypergraphs is equivalent to the classical Minimum Hitting Set (also known as the Minimum Set Cover) problem. The minimum clique transversal problem is the special case where the hyperedges are the maximal cliques of a graph. Since a general graph may have exponentially many maximal cliques and the problem is \NP-hard in general, much of the algorithmic work has focused on restricted graph classes in which the structure of maximal cliques can be exploited.
Even under such restrictions, the problem remains computationally difficult in many cases. In particular, the minimum clique transversal problem is \NP-complete already for chordal graphs and even for split graphs~\cite{DBLP:journals/siamdm/ChangFT93}, as well as for several other natural classes that still have only polynomially many maximal cliques, including cocomparability graphs, planar graphs, and line graphs~\cite{DBLP:journals/dam/GuruswamiR00}. 

On the positive side, polynomial-time algorithms have been obtained for a number of ``clique-friendly’’ classes. In the chordal world, this includes strongly chordal graphs and chordal graphs of bounded clique size, as well as some related subclasses~\cite{DBLP:journals/dam/ChangCCY96,DBLP:journals/dam/GuruswamiR00}. 
There are also polynomial-time algorithms for certain non-chordal classes in which maximal cliques can still be handled efficiently, for example, comparability graphs~\cite{DBLP:journals/ipl/BalachandranNR96}, distance-hereditary graphs~\cite{DBLP:journals/dam/LeeC06}, Helly circular-arc graphs, and cographs~\cite{DBLP:journals/dam/GuruswamiR00}. Thus, chordal graphs and their close relatives remain among the structurally richest settings in which both maximal cliques and clique transversals are reasonably well understood.

\medskip 

Clique coloring originates from the work of Duffus et al.~\cite{DBLP:journals/jct/DuffusSSW91} on two-coloring maximal antichains.
It investigates the two-coloring of maximal antichains in posets, which corresponds, via comparability graphs, to forbidding monochromatic maximal cliques in the associated graphs.
In contrast to clique transversal problems, which aim at hitting every maximal clique by selecting at least one vertex, clique coloring focuses on avoiding monochromatic maximal cliques by vertex colorings.
Although these two viewpoints impose different types of constraints, they are closely related, and in particular, optimization variants of clique coloring often exhibit transversal-like behavior.

Bacsó et al.~\cite{DBLP:journals/siamdm/BacsoGGPS04} systematically formulated clique coloring for general graphs by introducing the clique-chromatic number and studying its structural, algorithmic, and complexity-theoretic aspects.

A key feature distinguishing clique coloring from classical hypergraph coloring is that the underlying hypergraph, whose hyperedges correspond to maximal cliques, is given only implicitly through the input graph.
When all maximal cliques can be enumerated in polynomial time, as is the case for chordal graphs and several related classes, clique coloring admits polynomial-time verification and often falls into \NP.
In general graphs, however, the number of maximal cliques may be exponential, which makes even feasibility checking computationally difficult.

For example, Bacsó et al.~\cite{DBLP:journals/siamdm/BacsoGGPS04} showed that verifying whether a given coloring is a clique coloring is \coNP-complete, and that 2-clique-coloring is \NP-complete even for graphs of maximum degree three.
Later, Marx~\cite{DBLP:journals/tcs/Marx11} showed that for every fixed $k\ge 2$, the $k$-clique-coloring problem is $\SigmaTwoP$-complete, establishing the precise position of the problem in the polynomial hierarchy.
In particular, for $k=2$, the problem remains $\SigmaTwoP$-complete even when restricted to weakly chordal graphs~\cite{DBLP:journals/tcs/FilhoMF16}. Various hardness results have also been obtained for restricted graph classes.
For instance, 2-clique-coloring is polynomial-time solvable for planar graphs~\cite{DBLP:journals/jal/KratochvilT02}, whereas it is \NP-complete for $K_4$-free perfect graphs~\cite{DBLP:journals/jgt/Defossez06} and for graphs of maximum degree three~\cite{DBLP:journals/jal/KratochvilT02}.

On the other hand, despite these hardness results, many important graph classes are known to be 2-clique-colorable.
Defossez~\cite{DBLP:journals/jgt/Defossez06} showed that co-paw-free graphs (except $C_5$), $(P_5,C_5)$-free graphs, strongly perfect graphs, and Meyniel graphs admit 2-clique colorings.
Chordal graphs and comparability graphs are also 2-clique-colorable~\cite{ColoringCliqueHypergraphs}.
Furthermore, claw-free perfect graphs are 2-clique-colorable~\cite{DBLP:journals/siamdm/BacsoGGPS04}, and every connected claw-free graph of maximum degree at most four, other than an odd hole, admits a 2-clique coloring~\cite{DBLP:journals/dmtcs/BacsoT09}.
Related results have been obtained for claw-free planar graphs~\cite{DBLP:journals/ejc/ShanLK14}.
More generally, $P_{k+2}$-free graphs are $k$-clique-colorable~\cite{DBLP:journals/dm/GravierHM03}, and circular-arc graphs are known to be 3-clique-colorable~\cite{ColoringCliqueHypergraphs}.
For $K_3$-free graphs, clique coloring coincides with ordinary proper vertex coloring, since every maximal clique is an edge~\cite{DBLP:journals/siamdm/BacsoGGPS04}.
Consequently, 2-clique-colorability is decidable in polynomial time for this class.

\subsection{Our contributions}
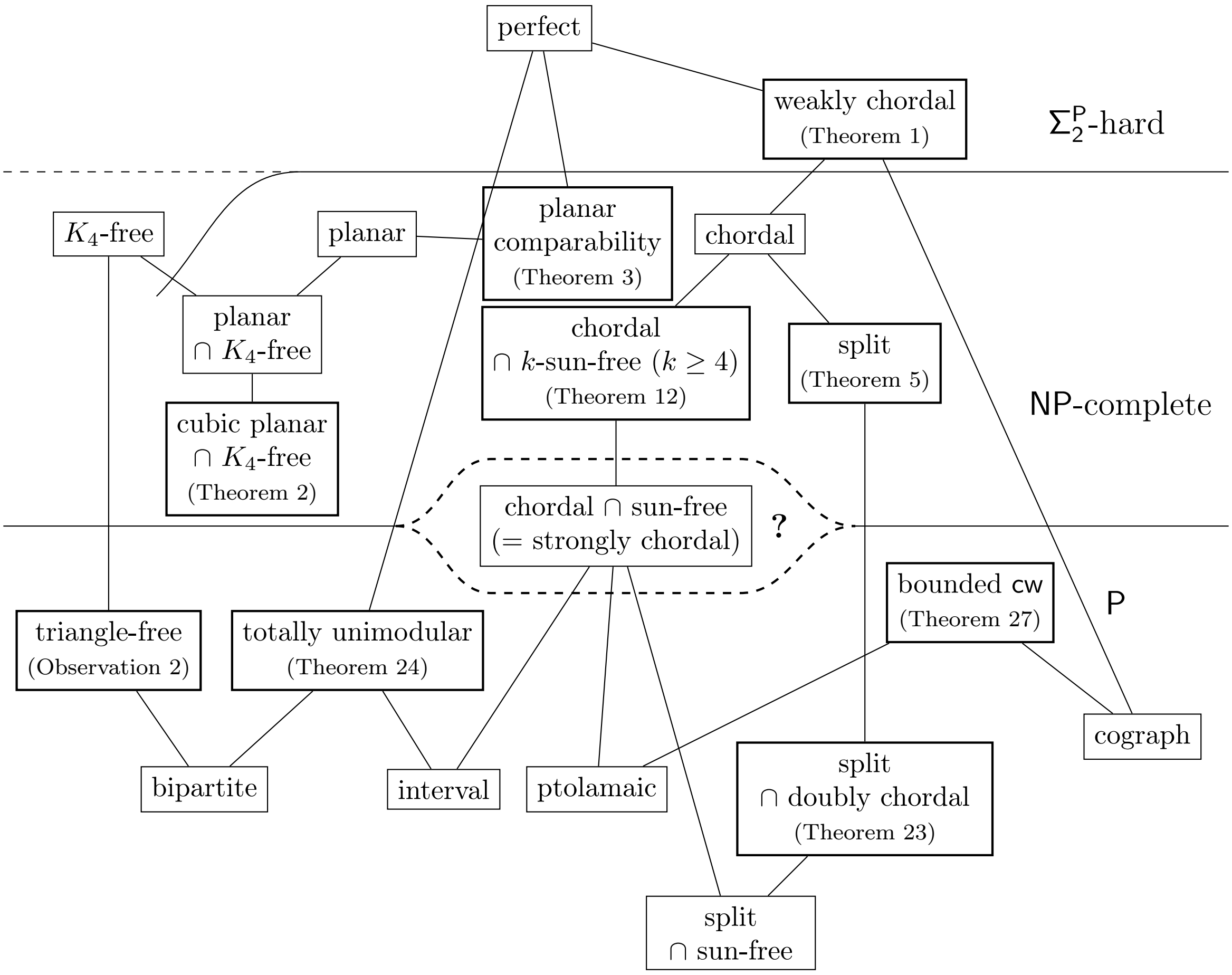
\begin{figure}[htb]
   \centering
\begin{tikzpicture}[
  x=1.2cm, y=1.2cm,
  scale=1.0, transform shape,
  font=\small,
  oval/.style={draw, ellipse, align=center, inner xsep=10pt, inner ysep=6pt},
  edge/.style={draw, line width=0.4pt}
]

\node[draw, align=center] (perfect) at (6.0,11.5) {{perfect}};

\node[draw, align=center] (K4free) at (1.5,9.35) {{$K_4$-free}};
\node[draw, align=center] (planar)   at (4.2,9.35) {planar};

\node[draw, align=center] (planarK4) at (3.0,8.30) {planar\\$\cap\ K_4$-free};

\node[draw, align=center, thick] (cubicplanar) at (3.0,7.00) {cubic planar\\$\cap\ K_4$-free \\ {\scriptsize (\cref{thm:k4-free})}};

\node[draw, align=center, thick] (weakly)   at (9.4,10.55) {weakly chordal \\ {\scriptsize (\cref{thm:wc})}};
\node[draw, align=center] (chordal)  at (8.2,9.35) {chordal};

\node[draw, align=center, thick] (chordalksun) at (6.8,8.00)
  {chordal\\$\cap\ k$-sun-free $(k\ge 4)$\\ {\scriptsize (\cref{thm:recursively_chordal})}};

\node[draw, align=center, thick] (split)    at (9.4,8.00) {split \\ {\scriptsize (\cref{thm:w2-hard})}};

\node[draw, align=center, thick] (bcw) at (10.5,5.50) {bounded \cw \\ {\scriptsize (\cref{thm:fpt-cw})}};

\node[draw, align=center, thick] (planarcomp) at (6.4,9.25) {planar\\comparability\\{\scriptsize (\cref{thm:comparability})}};

\node[draw, align=center] (chordalsun) at (6.8,6.30) {chordal $\cap$ sun-free \\ ($=$ strongly chordal)};

\node[draw, align=center, thick] (triangle) at (1.5,5.00) {triangle-free \\ {\scriptsize (\cref{obs:triangle-free})}};
\node[draw, align=center, thick] (tumu)     at (4.1,5.00) {totally unimodular \\ {\scriptsize (\cref{thm:tu})}};

\node[draw, align=center] (bip)      at (2.5,3.55) {bipartite};
\node[draw, align=center] (interval) at (5.0,3.55) {interval};
\node[draw, align=center] (ptol)     at (6.6,3.55) {ptolamaic};

\node[draw, align=center, inner xsep=8pt, thick] (splitdc) at (9.4,3.45) {split\\$\cap$ doubly chordal\\ {\scriptsize (\cref{cor:splitdc})}};
\node[draw, align=center, inner xsep=8pt] (splitsun) at (8.0,2.05) {split\\$\cap$ sun-free};

\node[draw, align=center] (cograph)  at (12.3,4.10) {cograph};

\draw[edge] (3.5,10.0) -- (13.2,10.0);
\draw[edge] (2.0,8.7) to[out=45,in=180] (3.5,10.0);
\draw[dashed, edge] (0.4,10.0) -- (3.5,10.0);
\draw[edge] (0.4,6.3) -- (4.5,6.3);
\draw[dashed, thick]  (4.5,6.3) to[out=0,in=180] (5.5,7.0) -- (8.1,7.0) to[out=0,in=180] (9.3,6.3);
\draw[dashed, thick]  (4.5,6.3) to[out=0,in=180] (5.5,5.6) -- (8.1,5.6) to[out=0,in=180] (9.3,6.3);
\draw[edge] (9.3,6.3) -- (13.2,6.3);

\node[anchor=west] at (11.2,10.5) {\large $\SigmaTwoP$-hard};
\node[anchor=west] at (11.0,7.55) {\large \NP-complete};
\node[anchor=west] at (8.3,6.3) {\large \textbf{?}};
\node[anchor=west] at (11.8,5.5) {\large \P};

\draw[edge] (K4free) -- (triangle);
\draw[edge] (K4free) -- (planarK4);
\draw[edge] (planar) -- (planarK4);
\draw[edge] (cubicplanar) -- (planarK4);

\draw[edge] (perfect) -- (planarcomp);
\draw[edge] (planar)  -- (planarcomp);

\draw[edge] (perfect) -- (weakly);
\draw[edge] (perfect) -- (tumu);
\draw[edge] (weakly) -- (chordal);
\draw[edge] (weakly) -- (cograph);

\draw[edge] (bcw) -- (cograph);
\draw[edge] (bcw) -- (ptol);

\draw[edge] (chordal) -- (chordalksun);
\draw[edge] (chordal) -- (split);

\draw[edge] (chordalksun) -- (chordalsun);

\draw[edge] (split) -- (splitdc);
\draw[edge] (splitdc) -- (splitsun);

\draw[edge] (chordalsun) -- (ptol);
\draw[edge] (chordalsun) -- (interval);
\draw[edge] (chordalsun) -- (splitsun);

\draw[edge] (triangle) -- (bip);
\draw[edge] (tumu) -- (bip);
\draw[edge] (tumu) -- (interval);

\end{tikzpicture}

    \caption{Graph classes and summary of results.}
    \label{fig:graphclasses}
\end{figure}

\cref{fig:graphclasses} summarizes our results on the complexity of \MCBC on various graph classes.
Our main contributions are as follows.

\begin{itemize}
  \item \textbf{High-level hardness.}
        We prove that \MCBC is \SigmaTwoP-hard even on weakly chordal graphs (\cref{thm:wc}).
        This does not directly follow from the known \SigmaTwoP-completeness of deciding
        $2$-clique colorability on weakly chordal graphs, because our instances are promised
        to be $2$-clique colorable and the hardness lies in optimizing the number of black vertices.
        We also show that \MCBC is \NP-complete on cubic planar graphs (\cref{thm:k4-free}) 
        and on $k$-sun-free chordal graphs for every fixed $k\ge 4$ (\cref{thm:recursively_chordal}).
       In \cref{fig:graphclasses}, we place the class of $K_4$-free graphs in the \NP\ region, but outside the \NP-complete area, since deciding 2-clique-colorability is \NP-hard while the problem admits polynomial-time verification.
  \item \textbf{Polynomial-time solvability.}
        We show that \MCBC on totally unimodular graphs (\cref{thm:tu}) is polynomially solvable.
        For split graphs, we show that any polynomial-time algorithm for the minimum clique transversal problem can be turned into a polynomial-time algorithm for \MCBC, so on split graphs the two problems have essentially the same algorithmic difficulty.
        Since \MCBC is already hard on split graphs, this does not make the whole class tractable, but it immediately yields polynomial-time solvability on split graphs that are doubly chordal (\cref{cor:splitdc}).

  \item \textbf{FPT in clique-width / modular-width.}
    We design an FPT algorithm parameterized by the clique-width of the input graph (\cref{thm:fpt-cw}). The result is based on a meta-theorem. 
    As an immediate consequence, \MCBC is solvable in polynomial time on several classes of bounded clique-width, including Ptolemaic graphs and cographs.
    We also give a concrete $O^*(4^\mw)$-time algorithm, where $\mw$ is the modular-width of the input graph (\Cref{thm:fpt-mw}). 
  \item \textbf{W-hardness for the solution size.}
        When parameterized by the size of the black vertex set, \MCBC is \WTwo-hard even on split graphs (\cref{thm:w2-hard}), so fixed-parameter tractability for this parameter alone is unlikely.

  \item \textbf{Exact exponential-time algorithm.}
        We give an $O(2^n)$-time exact algorithm for \MCBC on $n$-vertex graphs.
        A naive approach that enumerates all maximal cliques and then tries all colorings
        leads to a running time of $O\bigl((2\cdot 3^{1/3})^n\bigr)$,
        whereas our algorithm uses fast zeta transforms to improve this to $O(2^n)$.
\end{itemize}

Taken together, these results nearly pin down the boundary between \NP-completeness and polynomial-time solvability
for \MCBC on the standard graph classes shown in \cref{fig:graphclasses}.
The only standard class in this landscape whose status remains open is that of strongly chordal graphs.
Since the minimum clique transversal problem is known to be polynomial-time solvable on strongly chordal graphs,
the complexity of \MCBC on this class is a natural and interesting open problem.

\subsection{Paper organization}
The remainder of this paper is organized as follows.
In \cref{sec:pre}, we give the formal problem definition and introduce basic terminology.
\cref{sec:hardness} establishes several hardness results, including \SigmaTwoP-hardness, \NP-completeness, and \WTwo-hardness.
\cref{sec:P} then turns to graph classes that admit polynomial-time algorithms.
In \cref{sec:exact}, we present an exact exponential-time algorithm running in $O^*(2^n)$ time.
Finally, \cref{sec:fpt} establishes fixed-parameter tractability with respect to clique-width and gives a concrete FPT algorithm with respect to modular-width.

\section{Preliminaries}\label{sec:pre}

We assume that the readers have basic knowledge about polynomial time hierarchy and parameterized complexity (see e.g.~\cite{DBLP:books/daglib/0023084,DBLP:series/txtcs/FlumG06}).

We follow the standard notations in graph theory (see e.g.~\cite{diestel2025graph}).
Let $G = (V, E)$ be a graph.
For a graph $H$, we say that $G$ is \emph{$H$-free} if $G$ does not contain $H$ as an induced subgraph.
A vertex set $C \subseteq V$ is called a \emph{clique} of $G$ if $E(G[C]) = \binom{C}{2}$.
A clique $C$ of $G$ is called a \emph{maximal clique} of $G$ if there is no clique of $G$ that is a proper super set of $C$.
A vertex set $C \subseteq V$ is called an \emph{independent set} of $G$ if $E(G[C]) = \emptyset$.

\paragraph{Colorings}

A \emph{(proper) $k$-coloring} of $G$ is a function $c \colon V \to \{0, \dots, k-1\}$ such that every $\{u, v\} \in E$ satisfies $c(u) \neq c(v)$.
A \emph{$k$-clique-coloring} of $G$ is a function $c \colon V \to \{0, \dots, k-1\}$ such that every maximal clique $C$ of $G$ contains two vertices $u, v$ such that $c(u) \neq c(v)$.
When $G$ admits a $k$-clique-coloring, we say that $G$ is \emph{$k$-clique-colorable}.
For both of proper coloring and clique coloring, we may regard the codomain $\{0, \dots, k-1\}$ as colors.
Then, the problem we consider is formulated as follows.

\defproblem{\MCBC}
{A 2-clique-colorable graph $G = (V, E)$, an integer $k \geq 0$.}
{Is there a 2-clique-coloring $c \colon V \to \{0, 1\}$ of $G$ that assigns the color 1 to at most $k$ vertices?}

Throughout this paper, we may refer to the two colors $0, 1$ as \emph{white} and \emph{black}, respectively.
Since testing 2-clique-colorability is already \SigmaTwoP-hard~\cite{DBLP:journals/tcs/Marx11}, we may treat \MCBC as a promise problem\footnote{Strictly speaking, the inputs of a decision problem is $\{0, 1\}^*$ and we have to assign $\mathrm{YES}$ or $\mathrm{NO}$ for every input. Since for \MCBC distinguishing instances we want to consider from the others might be already difficult, we may assume that only 2-clique-colorable graphs are given as $G$. For more details regarding promise problems, we refer the readers to a survey by Goldreich~\cite{DBLP:conf/birthday/Goldreich06a}.}.
Due to this reason, we do not discuss completeness intentionally in some hardness results.

\paragraph{Graph families and classes}

For $k \geq 1$, $K_k$ denotes the complete graph on $k$ vertices.
For $k \geq 3$, $C_k$ denotes the cycle on $k$ vertices.
We may also refer $K_3$ ($=C_3$) as a \emph{triangle}.
For $k \geq 3$, \emph{$k$-sun} is the graph obtained from $C_{2k}$ with a cycle $(v_1, v_2, \dots, v_{2k})$ by adding an edge $\{v_{2i}, v_{2j}\}$ for every $1 \leq i < j \leq k$.

A graph $G$ is \emph{planar} if it admits a \emph{planar drawing}, namely, an embedding of $G$ into the plane such that the edges do not cross pairwise.
A graph $G$ is \emph{split} if $V(G)$ admits a bipartition $(V_1, V_2)$ such that $V_1, V_2$ are a clique and an independent set of $G$, respectively.
A graph $G$ is \emph{interval} if there exists a set of intervals whose intersection graph is isomorphic to $G$.
A graph $G = (V, E)$ is \emph{comparability} if it admits a \emph{transitive orientation}, that is, an orientation $\vec{G} = (V, \vec{E})$ of $G$ such that, for any three distinct vertices $a, b, c \in V$, if $(a, b) \in \vec{E}$ and $(b, c) \in \vec{E}$, then $(a, c) \in \vec{E}$.

A graph $G$ is \emph{chordal} if it is $C_t$-free for every $t \geq 4$.
A graph $G$ is \emph{weakly chordal} if both of $G$ and its complement $\overline{G}$ are $C_t$-free for every $t \geq 5$.
%
A chordal graph $G$ is \emph{strongly chordal} if every cycle of $G$ has an \emph{odd chord}, namely, an edge whose endpoints have an odd distance in the cycle.
It is known that a graph $G$ is strongly chordal if and only if it is chordal and $k$-sun-free for every $k \geq 3$~\cite[Theorem 4.1]{DBLP:journals/dm/Farber83}.
A graph $G$ is \emph{dually chordal} if $G$ contains a spanning tree $T$ such that for every maximal clique $C$ of $G$ the induced subgraph $T[C]$ is a tree.
A chordal graph $G$ is \emph{doubly chordal} if it is also \emph{dually chordal}.

\paragraph{Clique-width}

The \emph{clique-width} of a graph $G$ is the minimum number of labels required to construct a (labeled) graph isomorphic to $G$ with the following four operations:
\begin{itemize}
    \item Create a graph with a single labeled vertex. (leaf)
    \item For two graphs $G$ and $H$, take their disjoint union. (union)
    \item For some $i, j$, add an edge between every pair of vertices with labels $i, j$. (connect)
    \item For some $i, j$, change the labels of vertices with label $i$ to $j$. (relabel)
\end{itemize}
For $k \geq 1$, a \emph{$k$-expression tree} is an expression tree that represents a construction of a graph using the above four operations with $k$ labels, whose internal nodes consist of union, connect, and relabel nodes.

\section{Hardness results}\label{sec:hardness}
\subsection{\SigmaTwoP-hardness for weakly chordal graphs}
In this section, we prove that \MCBC is \SigmaTwoP-hard even on weakly chordal graphs.
At first sight, this might look like a straightforward consequence of the known
\SigmaTwoP-completeness of deciding 2-clique colorability on weakly chordal graphs.
However, \MCBC is studied as a promise problem whose input graphs are assumed to be
2-clique-colorable, and the hardness we establish here comes from optimizing the number of
black vertices under this promise.

\begin{thm}\label{thm:wc}
  \MCBC is \SigmaTwoP-hard, even if the input graph is a weakly chordal graph.
\end{thm}

\begin{proof}
    Our reduction is inspired by the technique of \cite{DBLP:journals/tcs/FilhoMF16} to show the \SigmaTwoP-hardness of \TwoCC on weakly chordal graphs. We slightly modify the construction to ensure 2-clique-colorability and to simplify the weak chordality proof by leveraging the constraints on the solution size $k$.
    In this proof, following notations of Marx~\cite{DBLP:journals/tcs/Marx11}, we say that an edge is \emph{flat} if it is a maximal clique and a vertex is \emph{simple} if it is contained in no triangle, or equivalently, incident only to flat edges.

    We show the \SigmaTwoP-hardness by a reduction from \QSATTwo, which is defined as follows.
    This problem is the well-known \SigmaTwoP-complete problem~\cite{DBLP:journals/tcs/Wrathall76}.

    \defproblem{\QSATTwo}
    {A $3$-DNF formula $\Phi(X, Y)$ (where $X = (x_1, \dots, x_n), Y = (y_1, \dots, y_m)$).}
    {Is there a truth assignment $\varphi_X$ to $X$ such that for every assignment $\varphi_Y$ to $Y$, the formula $\Phi(X, Y)$ evaluates to true?}

    We assume that no term in $\Phi$ contains contradicting literals, as such term will never be satisfied.

    \paragraph{Construction}
    
    Let $\langle{\Phi(X, Y)}\rangle$ be an instance of \QSATTwo.
    Let $n = |X|, m = |Y|$ and $q$ be the number of terms in $\Phi$, and write $\Phi = T_1 \lor \dots \lor T_q$ where each $T_\ell$ is a term.
    For this instance, we construct an instance $\langle{G, k}\rangle$ of \MCBC.

    To construct the graph $G$, we use a gadget $\mathrm{NAS}$, which was used in~\cite{DBLP:journals/tcs/FilhoMF16}.
    The gadget $\mathrm{NAS}$ is the graph depicted in \cref{fig:nas}.
    For vertices $u, v$ of $G$, by \emph{attaching $\mathrm{NAS}$ to $u, v$}, we mean the operation of adding a copy of $\mathrm{NAS}$ to $G$ and identifying $u, v$ and $u', v'$ respectively.
    They showed that, by attaching the gadget $\mathrm{NAS}$ to $u, v$, we can force any 2-clique coloring of $G$ to color $u, v$ with different colors~\cite[Lemma 2]{DBLP:journals/tcs/FilhoMF16}.

    \begin{figure}[htb]
        \centering
        \includegraphics[page=1]{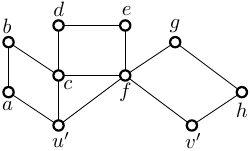}
        \caption{$\mathrm{NAS}$}
        \label{fig:nas}
    \end{figure}

    Now we are ready to construct the graph $G = (V, E)$.
    We first initialize $V$ with $\emptyset$ and $E$ with $\emptyset$, and then proceed as follows;
    see \cref{fig:sigma2phard} for an illustration of $G$ after the construction.
    Let $k = 5n + 2m + q + 1$.

    \begin{enumerate}
        \item To $V$, we add a vertex $w$, vertices $u_i, \overline{u_i}$ for each $x_i \in X$, and vertices $v_j, \overline{v_j}$ for each $y_j \in Y$.
        \item For every $1 \leq i \leq n$, we attach $\mathrm{NAS}$ to $u_i$ and $\overline{u_i}$.
        \item For every pair of distinct vertices $u, v \in \set{u_1, \overline{u_1}, \dots, u_n, \overline{u_n}, v_1, \overline{v_1}, \dots, v_m, \overline{v_m}, w}$, we add an edge $\set{u, v}$ if $\set{u, v}$ is not of the form $\set{u_i, \overline{u_i}}$ or $\set{v_j, \overline{v_j}}$.
        \item For each term $T_\ell$ of $\Phi$, we add two vertices $p_\ell, {p_\ell}'$ to $V$ and edges $\set{p_\ell, w}, \{p_\ell, {p_\ell}'\}$ to $E$.
        \item For each term $T_\ell$ and each positive literal $z \in \set{x_1, \dots, x_n, y_1, \dots, y_m}$, if $\overline{z}$ does not appear in $T_\ell$, we add an edge between $p_\ell$ and the vertex corresponding to $z$.
        \item For each term $T_\ell$ and each negative literal $\overline{z} \in \set{\overline{x_1}, \dots, \overline{x_n}, \overline{y_1}, \dots, \overline{y_m}}$, if $z$ does not appear in $T_\ell$, we add an edge between $p_\ell$ and the vertex corresponding to $\overline{z}$.
        \item For each vertex $v \in \set{v_1, \overline{v_1}, \dots, v_m, \overline{v_m}, w, {p_1}', \dots, {p_q}'}$, we attach $k + 1$ pendant vertices to $v$.
    \end{enumerate}
    This completes the construction.

    \begin{figure}[ht]
        \centering
        \includegraphics[page=1]{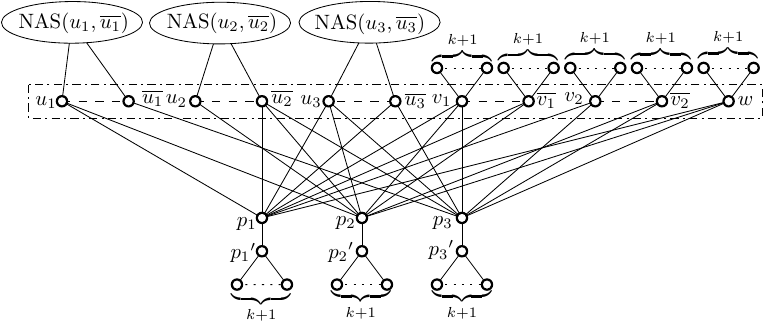}
        \caption{The graph $G$ we construct for $\Phi(X, Y) = (x_1 \land \overline{x_2} \land y_2) \lor (x_1 \land x_3 \land \overline{y_2}) \lor (\overline{x_1} \land \overline{x_2} \land y_1)$. The vertices $u_1, \overline{u_1}, \dots, u_n, \overline{u_n}, v_1, \overline{v_1}, \dots, v_m, \overline{v_m}, w$ form a clique minus $\{u_1, \overline{u_1}\}, \dots, \{u_n, \overline{u_n}\}, \{v_1, \overline{v_1}\}, \dots, \{v_m, \overline{v_m}\}$.}
        \label{fig:sigma2phard}
    \end{figure}
    
    We have the following observation directly from the construction.
    \begin{observation}\label{obs:sigma2p}
        Let $\varphi_X$ and $\varphi_Y$ be truth assignments to $X$ and $Y$, respectively.
        Let $S$ be the set of literal vertices corresponding to the literals that are true under these assignments.
        That is, for each  $u_i \in S$ (resp. $v_i \in S$) if $\varphi_X(x_i) = \mathrm{true}$ (resp. $\varphi_Y(y_j) = \mathrm{true}$), $\overline{u_i} \in S$ (resp. $\overline{v_j} \in S$) otherwise.
        Then, $\varphi_X$ and $\varphi_Y$ satisfy $\Phi(X, Y)$ if and only if there exists a term vertex $p_\ell$ adjacent to every vertex in $S$.
    \end{observation}
    \begin{proof}
        Fix a term $T_\ell$.
        By Steps 5 and 6 of the construction, the vertex $p_\ell$ is adjacent to a literal vertex in $S$ if and only if the complementary literal does not appear in $T_\ell$.
        Therefore, $p_\ell$ is adjacent to every vertex in $S$ if and only if every literal in $T_\ell$ is true under $(\varphi_X,\varphi_Y)$.
        This is equivalent to $T_\ell$ being satisfied.
        Since $\Phi = T_1 \lor \cdots \lor T_q$, the observation follows.
    \end{proof}
    
    \paragraph{$2$-Clique-colorability}
    
    We first show that the graph $G$ is $2$-clique-colorable.
    Let $c: V \to \set{0, 1}$ be a function such that $v$ is black if and only if $v$ (1) is of the form $u_i, v_j, \overline{v_j}, {p_\ell}'$, (2) belongs to $\set{b, d, f, h}$ in $\mathrm{NAS}(u_i, \overline{u_i})$, or (3) is a pendant vertex adjacent to $w$.
    We claim that c is a 2-clique-coloring of G.
    See \cref{fig:sigma2phard2} for an image of $c$.

    \begin{figure}[ht]
        \centering
        \includegraphics[page=2]{figures/sigma2phard_arxiv.pdf}
        \caption{$2$-clique-coloring $c$ we construct.}
        \label{fig:sigma2phard2}
    \end{figure}

    Let $K$ be a maximal clique of $G$.
    We claim that $K$ is not monochromatic.
    Since it is easy to see from \cref{fig:sigma2phard2} that a flat edge cannot be monochromatic, we may assume that $K$ is not a flat edge, and $K$ does not contain simple vertices.
    The only vertices in $\mathrm{NAS}(u_i, \overline{u_i})$ that are not simple are $c$ and $f$.
    Observe that these vertices are adjacent only to vertices of $\mathrm{NAS}(u_i, \overline{u_i})$, and thus any maximal clique containing them is not monochromatic.
    Consequently, we may assume that $K$ contains no vertex from $\mathrm{NAS}(u_i, \overline{u_i})$ other than $u_i$ and $\overline{u_i}$.
    Therefore, it suffices to consider the case where $K$ consists of some of the vertices of the form $u_i, \overline{u_i}, v_j, \overline{v_j}, p_\ell$ and $w$.
    Since the vertex $w$ is adjacent to all these vertices, $w$ must be contained in $K$.
    Since $w$ is white, $K$ cannot be monochromatic with black.
    Among white vertices, only $\overline{u_1}, \dots, \overline{u_n}, p_1, \dots, p_q, w$ can be in $K$.
    Note that all $\overline{u_i}$'s and $w$ are adjacent to both $v_1$ and $\overline{v_1}$, while each $p_\ell$ is adjacent to at least one of $v_1$ and $\overline{v_1}$.
    Since distinct $p_\ell$'s are independent, $K$ contains at most one $p_\ell$.
    Since both $v_1$ and $\overline{v_1}$ are black, $K$ cannot be monochromatic with white.

    \paragraph{Completeness}

    Suppose that $\langle{\Phi(X, Y)}\rangle$ is a yes-instance, and let $\varphi_X$ be its solution.
    We show that $\langle{G, k}\rangle$ is a yes-instance.
    
    We define a coloring $c: V \to \set{0, 1}$ based on the assignment $\varphi_X$ as follows:
    \begin{enumerate}
        \item Each vertex $u_i$ is colored black if and only if $\varphi_X(x_i) = 1$, and $\overline{u_i}$ is assigned the opposite color to $u_i$.
        \item All vertices in $\set{v_1, \overline{v_1}, \dots, v_m, \overline{v_m}, w, {p_1}', \dots, {p_q}'}$ are colored black.
        \item In each gadget $\mathrm{NAS}(u_i, \overline{u}_i)$, the vertices in $\set{b,d,f,h}$ are colored black if $\varphi_X(x_i) = 1$(i.e. the vertex $u_i$ is black); otherwise, the vertices in $\{a,c,e,g\}$ are colored black.
        \item All the remaining vertices are colored white.
    \end{enumerate}
    See \cref{fig:sigma2phard3} for an image of $c$.

    \begin{figure}[ht]
        \centering
        \includegraphics[page=3]{figures/sigma2phard_arxiv.pdf}
        \caption{$2$-clique-coloring $c$ we construct.}
        \label{fig:sigma2phard3}
    \end{figure}

    Let $K$ be a maximal clique of G.
    We claim that $K$ is  not monochromatic.
    Since it is easy to see from \cref{fig:sigma2phard3} that a flat edge cannot be monochromatic, it suffices to consider the case where $K$ consists of some of the vertices of the form $u_i, \overline{u_i}, v_j, \overline{v_j}, p_\ell$ and $w$.
    Since $w$ is adjacent to all of them, $w \in K$.
    Since $w$ is black, $K$ cannot be monochromatic with white.
    Assume that $K$ is monochromatic with black.
    Define the vertex sets $T_X = \set{u_i \mid \varphi_X(x_i) = 1} \cup \set{\overline{u_i} \mid \varphi_X(x_i) = 0}$.
    Then, all vertices in $T_X$ are colored black, and we have $T_X \subseteq K$.
    Furthermore, by the maximality of $K$, $K$ contains exactly one vertex from each pair $\{v_j, \overline{v_j}\}$.
    Let $\varphi_Y$ be the assignment for $Y$ such that $\varphi_Y(y_j) = 1$ if and only if $v_j \in K$.
    Since $\varphi_X$ is solution of $\langle{\Phi(X, Y)}\rangle$, $\Phi(X, Y)$ is satisfied for any $\varphi_Y$.
    By \Cref{obs:sigma2p}, there exists a term vertex $p_\ell$ that is adjacent to all vertices in $K$.
    This contradicts the maximality of $K$.

    The vertices in $T_X \cup \set{v_1, \overline{v_1}, \dots, v_m, \overline{v_m}, w, {p_1}', \dots, {p_q}'}$ are black.
    For the vertices in $\mathrm{NAS}(u_i, \overline{u_i}) - \set{u_i, \overline{u_i}}$, if $\varphi_X(x_i) = 1$, the four vertices $b,d,f,h$ are black (see \cref{fig:nas:a});
    otherwise, the four vertices $a,c,e,g$ are black (see \cref{fig:nas:b}).
    Thus, the total number of black vertices $|c^{-1}(1)|$ is bounded as follows:
    \begin{align*}
        |c^{-1}(1)| & = 5n + 2m + q + 1                             \\
                    & \leq 5n + 2m + q + 1 = k.
    \end{align*}

    \begin{figure}[ht]
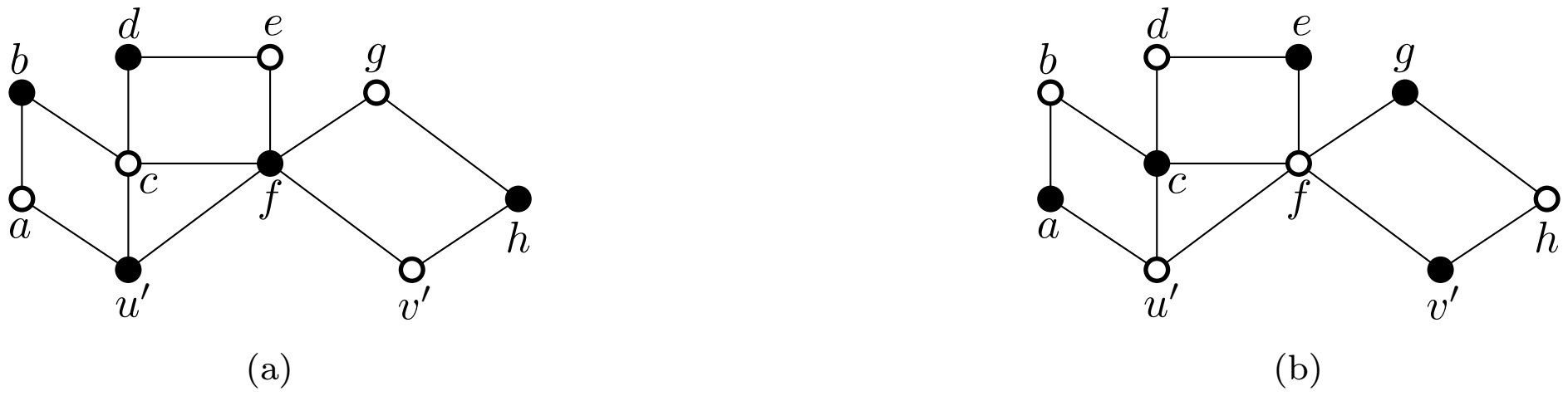

        \begin{subfigure}[b]{0.49\linewidth}
            \centering
            \includegraphics[page=2]{figures/nas.pdf}
            \subcaption{}
            \label{fig:nas:a}
        \end{subfigure}
        \begin{subfigure}[b]{0.49\linewidth}
            \centering
            \includegraphics[page=3]{figures/nas.pdf}
            \subcaption{}
            \label{fig:nas:b}
        \end{subfigure}
        \hfill
        \caption{Coloring of $\mathrm{NAS}$}
    \end{figure}

    \paragraph{Soundness}

    Suppose that $\langle{G, k}\rangle$ is a yes-instance and let $c:V \to \set{0, 1}$ be a $2$-clique-coloring of $G$ such that $|c^{-1}(1)| \leq k$.
    Let $\varphi_X$ be a truth assignment on $X$ such that $\varphi(x_i) = 1$ if and only if $u_i$ is black.
    We then show that $\varphi_X$ is a solution of the instance $\langle{\Phi(X, Y)}\rangle$.

    Suppose that $v_1$ is white.
    In this case, all the $k + 1$ pendant vertices adjacent to $v_1$ must be black.
    This implies $|c^{-1}(1)| \geq k + 1$, which leads to a contradiction.
    Therefore, $v_1$ must be black.
    The same argument applies to the vertices in $\{\overline{v_1}, v_2, \overline{v_2}, \dots, v_m, \overline{v_m}, w, {p_1}', \dots, {p_q}'\}$.
    Since each $\{p_\ell, {p_\ell}'\}$ is simple, every $p_\ell$ must be white.

    Let $\varphi_X$ be an assignment to the variables in $X$ such that $\varphi_X(x_i) = 1$ if and only if the vertex $u_i$ is black.
    Let $\varphi_Y$ be an assignment to the variables in $Y$.
    Define the vertex sets $T_X = \set{u_i \mid \varphi_X(x_i) = 1} \cup \set{\overline{u_i} \mid \varphi_X(x_i) = 0}$ and $T_Y = \set{v_j \mid \varphi_Y(y_j) = 1} \cup \set{\overline{v_j} \mid \varphi_Y(y_j) = 0}$.
    The set $K = T_X \cup T_Y \cup \set{w}$ is a clique, and all its vertices are black.
    Since $c$ is a $2$-clique-coloring, a monochromatic clique $K$ cannot be maximal.
    Thus, it must be contained in a larger clique that contains a white vertex.
    The only vertices that can be adjacent to all vertices in $K$ are $p_1, \dots, p_q$.
    Thus, there exists some $p_\ell$ that is adjacent to every vertex in $K$ (i.e., $K \cup \{p_\ell\}$ forms a clique).
    By \Cref{obs:sigma2p}, $\Phi(X, Y)$ is satisfied under $\varphi_X$ and $\varphi_Y$.

    \paragraph{Weak chordality}
    
    Suppose that $G$ contains a chordless cycle $C$ of length at least 5.
    Since every vertex in $C$ has degree at least 2, we may assume that $C$ is contained in the graph obtained by recursively deleting vertices of degree 1, namely, all pendant vertices and every ${p_\ell}'$, see \Cref{fig:wc:1}.
    If $C$ contains any vertex of $\mathrm{NAS}(u_i, \overline{u_i})$ other than $u_i$ and $\overline{u_i}$, then $C$ must also contain $u_i$, $\overline{u_i}$ and $f$.
    Therefore, it follows that $C$ consists only of vertices from the set of all $u_i, \overline{u_i}, v_j, \overline{v_j}, p_\ell$, the vertices $f$ in each $\mathrm{NAS}(u_i, \overline{u_i})$, and $w$.
    \begin{figure}[htbp]
        \centering
        \includegraphics[page=4]{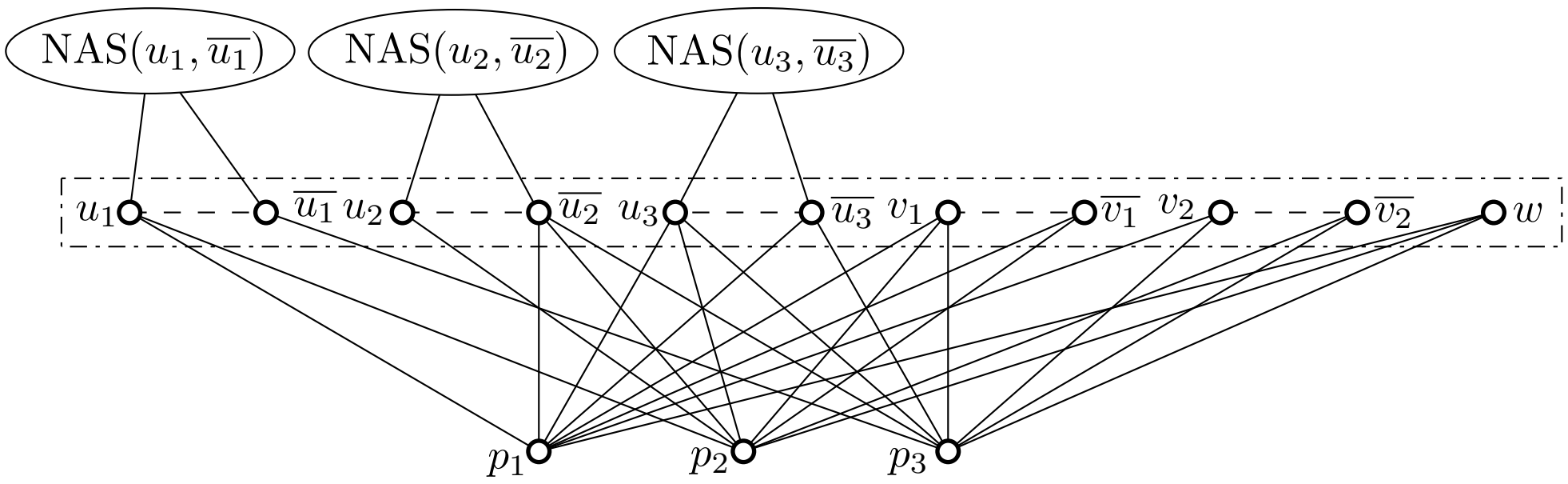}
        \caption{The resulting graph obtained by deleting vertices with degree 1.}
        \label{fig:wc:1}
    \end{figure}

    Let $S$ be a set of all $u_i, \overline{u_i}, v_j, \overline{v_j}$ and $w$ and let $T$ be a set of all $p_\ell$ and the vertices $f$ in each $\mathrm{NAS}(u_i, \overline{u_i})$.
    It can be verified that if $C$ contains four or more vertices from $S$, then $C$ necessarily has a chord.
    Now, consider the case where $C$ contains two or more vertices from $T$.
    Since $T$ is an independent set, $C$ must contain a path $(s_1, t_1, s_2, t_2, s_3)$ for some $s_1, s_2, s_3 \in S$ and $t_1, t_2 \in T$.
    In this case, since $s_2$ is adjacent to at least one of $s_1$ or $s_3$, it follows that $C$ has a chord.

    Suppose that the complement graph $\overline{G}$ of $G$ contains a chordless cycle $\overline{C}$ of length at least 6. 
    Note that $C_5$ is a self-complementary.
    Since any vertex $v$ in $\overline{C}$ has three nonadjacent vertices in $\overline{C}$, $v$ must be of degree at least 3 in $G$.
    Thus, we may assume that $\overline{C}$ is contained in the complement graph of a graph obtained by recursively deleting vertices of degree at most 2, namely, all pendant vertices and every ${p_\ell}'$ and the vertices of $\mathrm{NAS}(u_i, \overline{u_i})$ other than $u_i, \overline{u_i}$.
    Consequently, it follows that $\overline{C}$ consists only of vertices from the set of all $u_i, \overline{u_i}, v_j, \overline{v_j}, p_\ell$ and $w$.
    Moreover, $w$ is an isolated vertex in $\overline{G}$, thus it is not contained in $\overline{C}$.
    In the remaining complement graph, see \Cref{fig:wc:2}, the literal vertices induce a matching, while the term vertices induce a clique.
    Then it is easy to verify that the graph contains no chordless cycles of length 6 or greater.

    \begin{figure}[htbp]
        \centering
        \includegraphics[page=5]{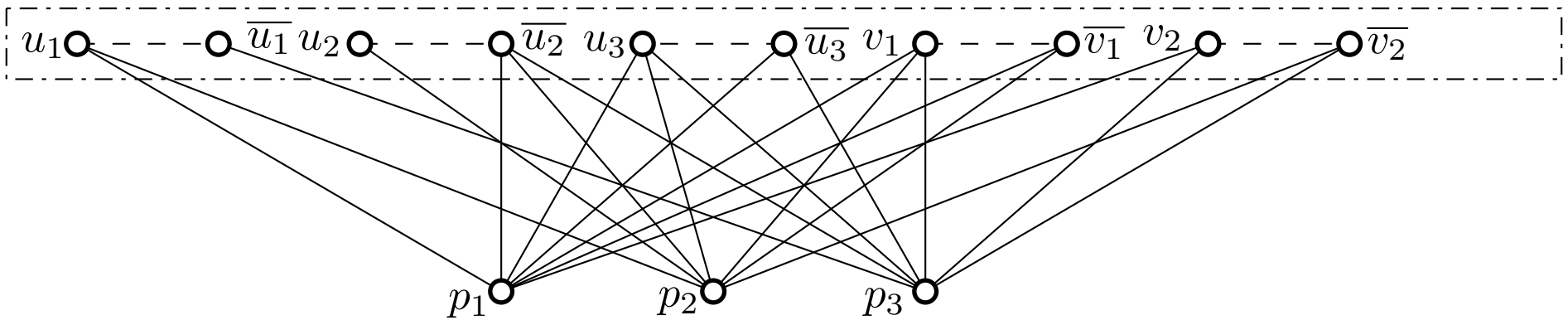}
        \caption{The resulting graph obtained by deleting vertices with degree at most 2 and $w$.}
        \label{fig:wc:2}
    \end{figure}
\end{proof}

\subsection{\NP-completeness for $K_4$-free cubic planar graphs}

Before proceeding to the next result, we give the following observation.

\begin{observation}\label{obs:triangle-free}
    When the graph $G$ is triangle-free, \MCBC can be solved in linear time.
\end{observation}

Remind that on triangle-free graphs clique colorings coincide with proper colorings.
This implies that when $G$ is triangle-free it must be a bipartite graph to admit a clique coloring with at most two colors.
Hence, when minimizing the number of black vertices, there is no choice other than coloring the smaller set of the bipartition (of a component) black, which can be easily done in linear time.
The next theorem indicates that we cannot hope for extending this idea to $K_4$-free graphs.

Let $\operatorname{vc}(G)$ denote the minimum size of a vertex cover of $G$ and $\operatorname{mcbc}(G)$ denote the minimum number of black vertices in a 2-clique coloring of $G$.

\begin{thm}\label{thm:k4-free}
  The $\MCBC$ problem on $K_4$-free cubic planar graphs is $\NP$-complete.
\end{thm}
\begin{proof}
    We show the reduction from \VC, which is \NP-hard even on cubic planar graphs~\cite{DBLP:journals/tcs/GareyJS76}.
    
    Let $G = (V, E)$ be a cubic planar graph.
    We construct a graph $G' = (V', E')$ from $G$ by replacing each edge with the following gadget:
    \begin{enumerate}
        \item subdivide the edge twice by introducing vertices $p$ and $q$, that is, replace edge $\{u, v\}$ with a path $(u, p, q, v)$.
        \item introduce a vertex $r$ adjacent to both $p$ and $q$,
        \item introduce five vertices $a,b,c,d,e$ such that $a, b, c, d$ induce a cycle $C_4$ and $e$ is adjacent to $b, c, d$,
        \item add an edge $\{r, a\}$.
    \end{enumerate}
    See \Cref{fig:k4-free:1} for the illustration of the correspondence of an edge $\{u, v\}$ and resulting gadget.
    \begin{figure}
        \centering
        \includegraphics[page=1]{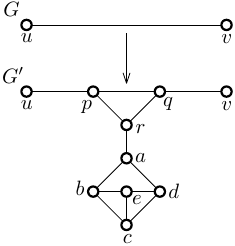}
        \caption{An illustration of resulting gadget corresponding to an edge $\{u, v\}$.}
        \label{fig:k4-free:1}
    \end{figure}
    
    Since $G$ is cubic planar, it is easy to verify that $G'$ is a cubic planar graph.
    
    We observe that all the maximal cliques in the gadget are edges $\{u, p\}$, $\{q, v\}$, $\{r, a\}$, $\{a, b\}$, $\{a, d\}$ and triangles $\{p, q, r\}$, $\{b, e, c\}$, $\{c, d, e\}$.
    Moreover, since the vertices in the gadget other than $u$ and $v$ are adjacent to no vertex of other gadget, the only maximal cliques that contain the inner vertices of the gadget are above cliques.
    Since all maximal cliques of $G'$ have size at most three, $G'$ is $K_4$-free.

    We claim that $\operatorname{mcbc}(G') = \operatorname{vc}(G) + 3|E|$.
    We first show that $\operatorname{mcbc}(G') \leq \operatorname{vc}(G) + 3|E|$.
    Let $C$ be a minimum vertex cover of $G$ with $|C| = \operatorname{vc}(G)$.
    Since $C$ is a vertex cover, for each edge $\{u, v\} \in E$, we have either $\{u, v\} \cap C = \{u\}$ or $\{u, v\} \cap C = \{v\}$ or $\{u, v\} \subseteq C$.
    We construct a coloring $c$ of $G'$, for each original edge $\{u, v\}$ and the corresponding gadget, depending on the pattern of $\{u, v\} \cap C$ as follows:
    \begin{itemize}
        \item if $\{u, v\} \cap C = \{u\}$ (resp. $\{u, v\} \cap C = \{v\}$), we color $u, q, a, c$ (resp. $v, p, a, c$) as black, and color the remaining vertices white, see \Cref{fig:k4-free:2:a},
        \item if $\{u, v\} \subseteq C$, we color $u, v, r, b, d$ as black, and color the remaining vertices white, see \Cref{fig:k4-free:2:b}.
    \end{itemize}
    
    By the above observation, we can easily confirm that $c$ is a 2-clique coloring of $G'$.
    Furthermore, in both cases, the number of black vertices in the gadget other than $u, v$ is exactly three.
    Therefore, we have $\operatorname{mcbc}(G') \leq |c^{-1}(1)| = \operatorname{vc}(G) + 3|E|$.
    
    \begin{figure}[htbp]
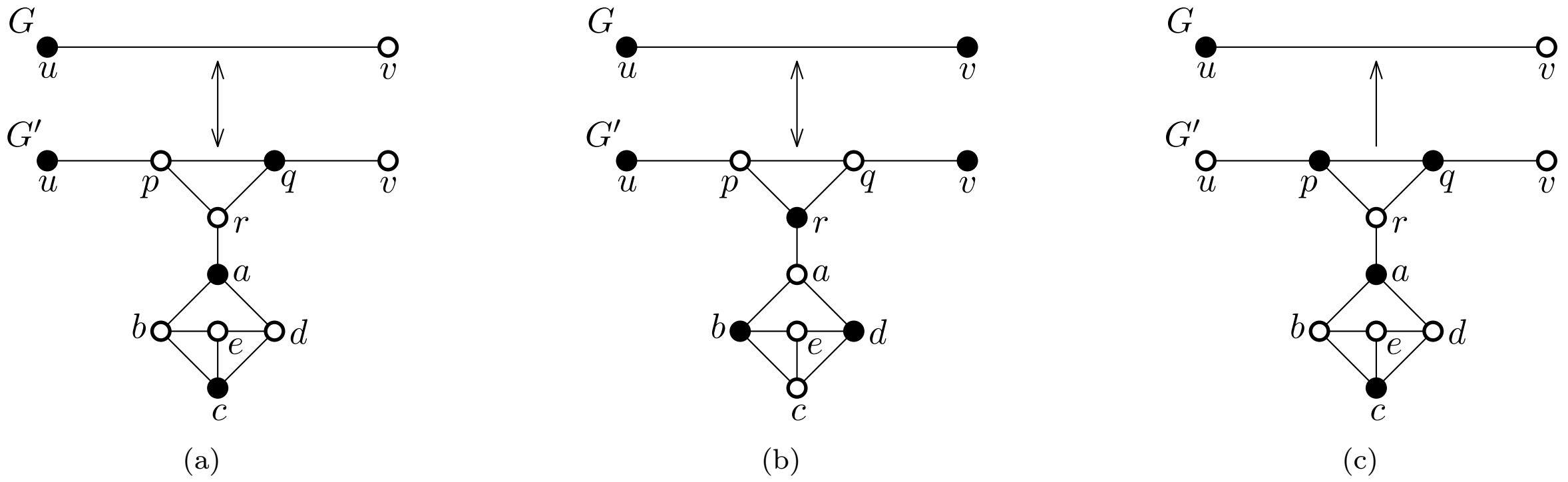

        \begin{subfigure}[b]{.30\linewidth}
          \centering
          \includegraphics[page=2]{figures/k4-free.pdf}
          \subcaption{}
          \label{fig:k4-free:2:a}
        \end{subfigure}
        \hfill
        \begin{subfigure}[b]{.30\linewidth}
          \centering
          \includegraphics[page=3]{figures/k4-free.pdf}
          \subcaption{}
          \label{fig:k4-free:2:b}
        \end{subfigure}
        \hfill
        \begin{subfigure}[b]{.30\linewidth}
          \centering
          \includegraphics[page=4]{figures/k4-free.pdf}
          \subcaption{}
          \label{fig:k4-free:2:c}
        \end{subfigure}
        \caption{The correspondence between a 2-clique coloring and a vertex cover for each edge.}
    \end{figure}

    Conversely, we show that $\operatorname{mcbc}(G') \geq \operatorname{vc}(G) + 3|E|$.
    Let $c$ be a minimum 2-clique coloring of $G'$ and let $S \subseteq V(G)$ be an arbitrary subset that can be constructed in the following manner:
    \begin{enumerate}
        \item let $S = \{v \in V(G) \mid c(v) = 1\}$;
        \item for each $\{u, v\} \in E(G)$, add either one of $u$ or $v$ to $S$ if $\{u, v\} \cap S = \emptyset$.
    \end{enumerate}
    It is clear that $S$ is a vertex cover of $G$ and it suffices to show that $\operatorname{mcbc}(G') - 3 |E| \geq |S|$ ($\geq \operatorname{vc}(G)$).
    Let $E_1 = \{ e \in E(G) \mid e \cap c^{-1}(1) \neq \emptyset \}$ and $E_2 = E(G) \setminus E_1$.
    Informally, $E_1$ is the set of edges to be covered by the first step and the edges in $E_2$ is covered in the second step.
    Now observe that each gadget contains three independent maximal cliques $\{p, q, r\}$, $\{a, b\}$, and $\{c, d, e\}$.
    This implies that each maximal clique contains at least one black vertex in $c$.
    Moreover, for edge $\{u, v\} \in E_2$, maximal clique $\{p, q, r\}$ in the corresponding gadget must contain at least two black vertices in $c$.
    Hence, as $S$ can be obtained from $c$ by (1) removing at least three inner black vertices in a gadget for $e \in E_1$, (2) removing at least four inner black vertices in a gadget for $e \in E_2$, and (3) adding at most one vertex for each $e \in E_2$, the size of $S$ is bounded from above as follows:
    \begin{align*}
        \operatorname{mcbc}(G') \underbrace{-3|E_1|}_{\text{(1)}} \underbrace{-4|E_2|}_{\text{(2)}} \underbrace{+|E_2|}_{\text{(3)}} = \operatorname{mcbc}(G') - 3|E| \geq |S|.
    \end{align*}
    
    It is clear that $G'$ is 2-clique-colorable since $V$ is a trivial vertex cover of $G$.
    Therefore, the theorem holds.
\end{proof}

\subsection{\NP-hardness for planar comparability graphs}

As before, we show that \MCBC is \NP-hard via a reduction from \VC, in which each edge is replaced by another gadget.

\begin{thm}\label{thm:comparability}
    \MCBC is \NP-complete on planar comparability graphs.
\end{thm}
Let $G$ be a planar graph, and let $n = |V(G)|$ and $m = |E(G)|$.
Label vertices of $G$ as $v_1, \dots, v_n$.
Throughout this section, we adopt the convention that every edge is written as $\{v_i, v_j\}$ with $i < j$.

\begin{figure}[htbp]
    \centering
    \begin{minipage}[b]{0.49\linewidth}
        \centering
        \includegraphics[page=1]{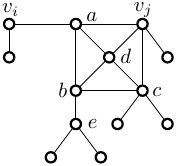}
        \caption{The gadget corresponding to an edge $\{v_i, v_j\}$.}
        \label{fig:comparability:1}
    \end{minipage}
    \begin{minipage}[b]{0.49\linewidth}
        \centering
        \includegraphics[page=2]{figures/comparability.pdf}
        \caption{A transitive orientation of the gadget.}
        \label{fig:comparability:2}
    \end{minipage}
\end{figure}

We construct a graph $G'$ by replacing each edge $\{v_i, v_j\}$ with the gadget shown in \cref{fig:comparability:1}; that is, for each edge $\{v_i, v_j\}$, we add the gadget and then identify all copies of each original vertex.
The gadget is constructed as follows: $(v_i, a, v_j)$ induces a path $P_3$; $(a, b, c, v_j)$ induces a $C_4$; $d$ is adjacent to all four vertices of this $C_4$; $e$ is adjacent to $b$; one pendant vertex is attached to each of $v_i$ and $v_j$; and two pendant vertices are attached to each of $e$ and $c$.

We first show that $G'$ is a planar comparability graph.
For each edge $\{v_i, v_j\} \in E(G)$, orient the edges of the corresponding gadget in $G'$ as shown in \cref{fig:comparability:2}.
In each gadget, it is straightforward to verify that the orientation is transitive.
Moreover, the original vertices $v_i$ and $v_j$ are sources in the corresponding gadget.
Consequently, every directed path of length two in the resulting orientation is contained in a single gadget: an original vertex cannot be the middle vertex of such a path, and every internal vertex belongs to only one gadget.
Hence the orientations of the gadgets together form a transitive orientation of $G'$, and thus $G'$ is a comparability graph.
Note that this implies the 2-clique-colorability of $G$~\cite{DBLP:journals/jct/DuffusSSW91}.

Moreover, the gadget is planar, as shown in \cref{fig:comparability:1}.
Given a planar drawing of $G$, we can replace each edge with the gadget preserving its planarity and obtain a planar drawing of $G'$.
Thus, $G'$ is a planar graph.

We next establish the following equality.
\begin{lem}
    $\operatorname{mcbc}(G') = \operatorname{vc}(G) + 4m$.
\end{lem}
\begin{proof}
    We first prove that $\operatorname{mcbc}(G') \leq \operatorname{vc}(G) + 4m$.
    Let $S$ be a minimum vertex cover of $G$, and color each original vertex black if and only if it belongs to $S$.
    Since $S$ is a vertex cover, for each edge $\{v_i, v_j\}$ at least one of $v_i$ and $v_j$ is black.

    For each of the three cases $\{v_i, v_j\} \cap S = \{v_i\}$, $\{v_i, v_j\} \cap S = \{v_j\}$, and $\{v_i, v_j\} \subseteq S$, color the internal vertices of the corresponding gadget as shown in \Cref{fig:comparability:3:a,fig:comparability:3:b,fig:comparability:3:c}, respectively; equivalently, color $\{c, d, e\}$, $\{a,c,e\}$, $\{d, e\}$ black in the three cases, respectively, and color the pendant vertices with the colors forced by their incident maximal edges.
    
    It is straightforward to verify that each of these colorings is a valid 2-clique-coloring of the gadget.
    Since distinct gadgets intersect only in original vertices, these local colorings together give a 2-clique-coloring of $G'$.
    In every gadget exactly four vertices other than $v_i$ and $v_j$ are black.
    Therefore the total number of black vertices is $|S| + 4m$, and hence $\operatorname{mcbc}(G') \leq \operatorname{vc}(G) + 4m$.

    \begin{figure}[htbp]
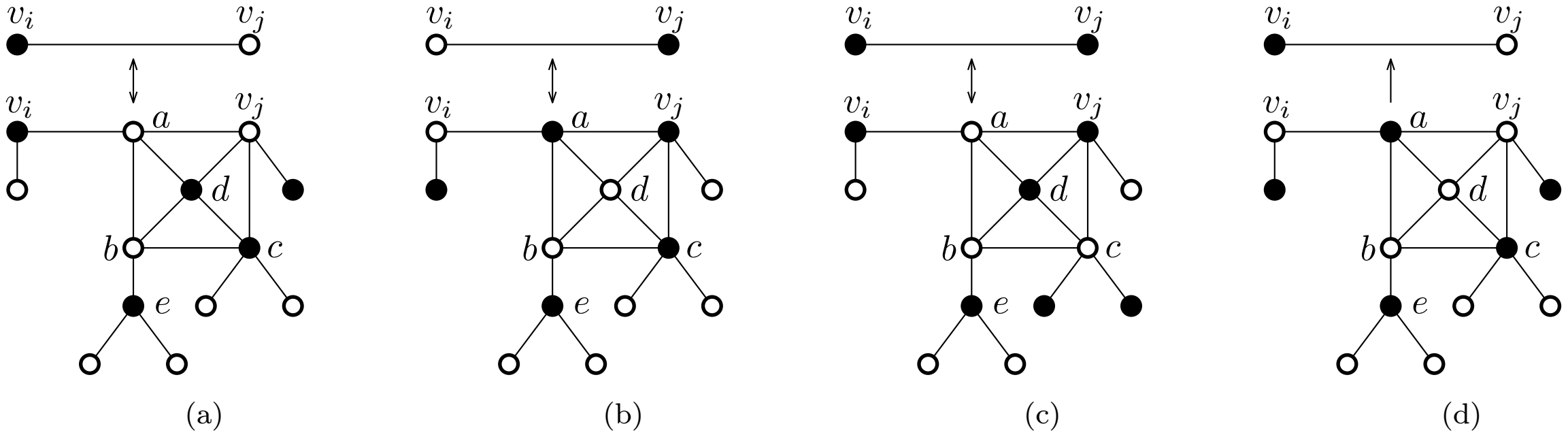

        \centering
        \begin{subfigure}[b]{.24\linewidth}
            \includegraphics[page=3]{figures/comparability.pdf}
            \subcaption{}
            \label{fig:comparability:3:a}
        \end{subfigure}
        \begin{subfigure}[b]{.24\linewidth}
            \includegraphics[page=4]{figures/comparability.pdf}
            \subcaption{}
            \label{fig:comparability:3:b}
        \end{subfigure}
        \begin{subfigure}[b]{.24\linewidth}
            \includegraphics[page=5]{figures/comparability.pdf}
            \subcaption{}
            \label{fig:comparability:3:c}
        \end{subfigure}
        \begin{subfigure}[b]{.24\linewidth}
            \includegraphics[page=6]{figures/comparability.pdf}
            \subcaption{}
            \label{fig:comparability:3:d}
        \end{subfigure}
        \caption{The relationship between a 2-clique-coloring of a gadget and a vertex cover of the corresponding edge $\{u, v\}$ in the original graph.}
        \label{fig:comparability:3}
    \end{figure}

    For the reverse inequality, let $f$ be an optimal 2-clique-coloring of $G'$.
    We construct a set $S \subseteq V(G)$ from $f$ as follows.
    For each edge $\{v_i, v_j\}$ and its corresponding gadget:
    \begin{itemize}
        \item if $v_i$ is black and $v_j$ is white, add $v_i$ to $S$;
        \item if $v_i$ is white and $v_j$ is black, add $v_j$ to $S$;
        \item if both $v_i$ and $v_j$ are black, add both $v_i$ and $v_j$ to $S$;
        \item if both $v_i$ and $v_j$ are white, add either $v_i$ or $v_j$ to $S$, say $v_i$.
    \end{itemize}
    By construction, $S$ is a vertex cover of $G$, since for every edge $\{v_i,v_j\}$, at least one of $v_i$ and $v_j$ is added to $S$.

    We now consider the coloring of each gadget.
    Since the internal vertices of different gadgets are disjoint, the optimality of $f$ implies that, for fixed colors of $v_i$ and $v_j$, the number of black vertices inside each gadget is minimized.
    
    Before considering the four cases, we observe that $b$ and $e$ must receive different colors, and the pendants of $e$ must be colored the same color as $b$.
    Therefore, among $b$, $e$, and the two pendant neighbors of $e$, the number of black vertices is three if $b$ is black, and one if $b$ is white.
    Similarly, among $c$ and its two pendant neighbors, the number of black vertices is one if $c$ is black, and two if $c$ is white.
    Also, every pendant vertex adjacent to $v_i$ or $v_j$ must be colored opposite to that of its neighbor.
    
    First, assume that $v_i$ is black and $v_j$ is white.
    Then $a$ must be white.
    Since $a$ and $v_j$ are white, $d$ must be black.
    Thus, $b$ and $c$ may be colored arbitrarily except that they cannot both be black.
    By the observation above, the minimum is attained by coloring $b$ white and $c$ black.
    Hence, exactly four vertices other than $v_i$ and $v_j$ are black.

    Next, assume that $v_i$ is white and $v_j$ is black.
    Then $a$ must be black.
    Since $a$ and $v_j$ are black, $d$ must be white.
    In this case, $b$ and $c$ cannot both be white.
    By the observation above, the minimum is attained by coloring $b$ white and $c$ black.
    Again, exactly four vertices other than $v_i$ and $v_j$ are black.

    Next, assume that both $v_i$ and $v_j$ are black.
    Then $a$ must be colored white.
    In this case, $d$ may be colored either color.
    If $d$ is white, then $b$ must be black, while $c$ may be colored either color; by optimality, $c$ is black.
    If $d$ is black, then $c$ must be white, while $b$ may be colored either color; by optimality, $b$ is white.
    In either case, exactly four vertices other than $v_i$ and $v_j$ are black.

    Finally, assume that both $v_i$ and $v_j$ are white.
    Then $a$ must be black.
    Again, $d$ may initially be colored either color.
    If $d$ is white, then $c$ must be black, while $b$ may be colored either color; by optimality, $b$ is white.
    This gives exactly five black vertices other than $v_i$ and $v_j$.
    If $d$ is black, then $b$ must be white, while $c$ may be colored either color; by optimality, $c$ is black.
    This gives six black vertices other than $v_i$ and $v_j$.
    Therefore, the optimal coloring has $d$ and $b$ white and $c$ black, and exactly five vertices other than $v_i$ and $v_j$ are black.

    For each gadget whose endpoints are not both white, there are exactly four black vertices other than $v_i$ and $v_j$.
    If both $v_i$ and $v_j$ are white, there are exactly five such black vertices, and in this case we add one of $v_i$ and $v_j$ to $S$.
    Therefore, we have $|S| \leq \operatorname{mcbc}(G') - 4m$, and thus, we obtain $\operatorname{mcbc}(G') \geq |S| + 4m \geq \operatorname{vc}(G) + 4m$.
    Therefore, we have $\operatorname{mcbc}(G') = \operatorname{vc}(G) + 4m$, which completes the proof.
\end{proof}

\VC is known to be \NP-complete even when the input graph $G$ is restricted to planar graphs~\cite{DBLP:journals/tcs/GareyJS76}.
Therefore, \cref{thm:comparability} holds.

\subsection{\WTwo-hardness for split graphs}

\begin{thm}\label{thm:w2-hard}
    \MCBC is \WTwo-hard when parameterized by $k$, even on split graphs.
\end{thm}

\begin{proof}
    We show the \WTwo-hardness by a parameterized reduction from \SetCover, which is defined as follows.
    This problem is known to be \WTwo-complete when parameterized by $d$~\cite{DBLP:journals/siamcomp/DowneyF95}.
    For simplicity, we exclude some trivial cases:
    we assume $d < m$ and $\bigcup_{S \in \mathcal{\mathcal{S}}} S = U$.

    \defproblem{\SetCover}
    {A set of integers $U = \{1, \dots, n\}$, a family of non-empty subsets $\mathcal{S}$ $=$ $\{S_1, \dots, S_m\}$ $\subseteq$ $2^U$, and an integer $d \geq 1$.}
    {Is there a family $\mathcal{T} \subseteq \mathcal{S}$ such that $|\mathcal{T}| \leq d$ and $\bigcup_{S \in \mathcal{T}} S = U$?}

    \paragraph{Construction}

    Let $\langle U, \mathcal{S}, d \rangle$ be an instance of \SetCover, $n = |U|$, and $m = |\mathcal{S}|$.
    For this instance, we construct an instance $\langle G = (V, E), k \rangle$ of \MCBC; see \cref{fig:w2hard:a}.
    Let $V$ be a set of $n + m$ vertices consisting of $u_1, \dots, u_n$ and $s_1, \dots, s_m$.
    Let $E = \{\{s_i, s_j\} \mid 1 \leq i < j \leq m\}$.
    Then, for every $1 \leq i \leq n$ and $1 \leq j \leq m$, we add $\{u_i, s_j\}$ to $E$ if $i \in S_j$.
    Lastly, we let $k = d$.
    It is easy to see that the graph $G$ is a split graph, consisting of an independent set $\{u_1, \dots, u_n\}$ and a clique $\{s_1, \dots, s_m\}$.
    Note that this also implies the 2-clique-colorability of $G$~\cite{ColoringCliqueHypergraphs}.

    \begin{figure}[ht]
        \begin{subfigure}[b]{.49\textwidth}
            \centering
            \includegraphics[page=1]{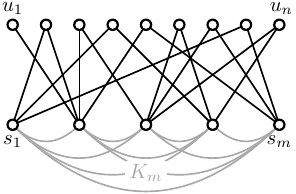}
            \subcaption{}
            \label{fig:w2hard:a}
        \end{subfigure}
        \hfill
        \begin{subfigure}[b]{.49\textwidth}
            \centering
            \includegraphics[page=2]{figures/w2hard.pdf}
            \subcaption{}
            \label{fig:w2hard:b}
        \end{subfigure}
        \caption{The graph $G$ and its 2-clique-coloring $c$ we construct.}
    \end{figure}

    \paragraph{Completeness}

    Suppose that $\langle U, \mathcal{S}, d \rangle$ is a yes-instance and let $\mathcal{T} \subseteq \mathcal{S}$ be its solution.
    We show that $\langle G, k \rangle$ is a yes-instance.
    Let $t = |\mathcal{T}|$ and $j(1), \dots, j(t)$ denote the indices of subsets in $\mathcal{T}$; namely, $\mathcal{T} = \{S_{j(1)}, \dots, S_{j(t)}\}$.
    Let $c \colon V \to \{0, 1\}$ be a function such that $c(v) = 1$ if and only if $v \in \{s_{j(1)}, \dots, s_{j(t)}\}$ (see \cref{fig:w2hard:b}).
    We claim that $c$ is a 2-clique-coloring of $G$.

    Observe that every maximal clique $C$ of $G$ is either (1) $N[u_i]$ for some $u_i$, or (2) $\{s_1, \dots, s_m\}$.
    Let us confirm that $C$ contains both white and black vertices in the above two cases.
    In the first case, as $\bigcup_{S \in \mathcal{T}} S = U$, there exists $S_j \in \mathcal{T}$ containing $i$.
    Hence, $C$ contains $u_i$ colored in white and $s_j$ colored black.
    Also in the second case $C$ satisfies the condition, as $1 \leq d < m$ by the assumption.

    \paragraph{Soundness}

    Suppose that $\langle G, k \rangle$ is a yes-instance and let us take a 2-clique-coloring $c$ of $G$ with at most $k$ black vertices.
    Let $\mathcal{T} = \emptyset$.
    For each $s_j$ with $c(s_j) = 1$, let us add the set $S_j$ to $\mathcal{T}$.
    For each $u_i$ with $c(u_i) = 1$, let us add an arbitrary subset in $\mathcal{S}$ that contains $i$ to $\mathcal{T}$.
    We then show that $\mathcal{T}$ obtained in this manner is a solution of the instance $\langle U, \mathcal{S}, d \rangle$.

    It is clear that $|\mathcal{T}| \leq k = d$.
    Hence, it remains to show that every $i \in U$ is contained in some $S_j \in \mathcal{T}$.
    The case when $c(u_i) = 1$ is clear.
    When $c(u_i) = 0$, consider $C_i = N[u_i]$.
    Note that $C_i$ is a maximal clique of $G$, as $u_i$ has some neighbors by the assumption that $\bigcup_{S \in \mathcal{S}} S = U$.
    Since $c$ is a 2-clique-coloring and $c(u_i) = 0$, there exists some $s_j \in C_i$ such that $c(s_j) = 1$.
    By the construction of $G$ and $\mathcal{T}$, $i \in S_j \in \mathcal{T}$ follows.
\end{proof}

\begin{corollary}
\MCBC is \NP-complete even on split graphs.
\end{corollary}

\begin{thm}
    \MCBC is {\XP} parameterized by k.
\end{thm}
\begin{proof}
    We show that \MCBC can be solved in $n^{\mathcal{O}(k)}$ time.
    An instance $\langle{G, k}\rangle$ of \MCBC is yes if and only if there exists a set $S \subseteq V$ with $|S| \leq k$ such that neither $S$ nor $V \setminus S$ contains a maximal clique of $G$.
    Note that, although we can enumerate all $S$'s in $n^{\mathcal{O}(k)}$ time, verifying the conditions is not straightforward since the size of $V \setminus S$ is unbounded.
    In the following, we show that both conditions can be in fact checked in $n^{\mathcal{O}(k)}$ time for each $S$.

    First, we can check whether $S$ contains a maximal clique of $G$ by enumerating all subsets of $S$.
    There are at most $2^k$ such subsets, and for each of them we can check in polynomial time whether it is a maximal clique of $G$.
    Thus, this condition can be checked in $2^k n^{\mathcal{O}(1)}$ time.

    To check whether $V \setminus S$ contains a maximal clique of $G$, we use the following claim.
    \begin{claim}
        The following statements are equivalent.
        \begin{enumerate}[label=(\roman*)]
            \item The set $V \setminus S$ contains no maximal clique of $G$.
            \item For every clique $C \subseteq V \setminus S$ with $|C| \leq k$, there exists a vertex $v \in S$ that is adjacent to every vertex of $C$.
        \end{enumerate}
    \end{claim}
    \begin{proof}
        Suppose that (i) holds, and let $C \subseteq V \setminus S$ be a clique with $|C| \leq k$.
        Extend $C$ to a maximal clique $K$ of $G$.
        By (i), $K$ is not contained in $V \setminus S$, and hence $K \cap S \neq \emptyset$.
        Let $v \in K \cap S$.
        Since $C \subseteq K$, the vertex $v$ is adjacent to every vertex of $C$.
        Thus, (ii) holds.

        Conversely, suppose that (ii) holds.
        For contradiction, assume that there exists a maximal clique $K$ of $G$ such that $K \subseteq V \setminus S$.
        Since $K$ is maximal, for every vertex $v \in S$, there exists a vertex $c_v \in K$ that is not adjacent to $v$.
        Let $C = \{c_v \mid v \in S\}$.
        Since $C \subseteq K$, the set $C$ is a clique, and $|C| \leq |S| \leq k$.
        By (ii), there exists a vertex $v \in S$ that is adjacent to every vertex of $C$.
        However, by construction, $c_v \in C$ and ${v,c_v} \notin E$, a contradiction.
    \end{proof}

    By the claim, for a fixed $S$, we can check whether $V \setminus S$ contains a maximal clique of $G$ by enumerating all subsets $C \subseteq V \setminus S$ of size at most $k$.
    For each such set $C$, we first check whether $C$ is a clique and, if so, whether some vertex of $S$ is adjacent to every vertex of $C$.
    Since there are at most $n^{\mathcal{O}(k)}$ choices for $C$, this can be done in $n^{O(k)}$ time.

    Finally, there are at most $n^{O(k)}$ choices for $S \subseteq V$ with $|S| \leq k$.
    Therefore, by enumerating all such sets $S$ and performing the above checks, we can solve \MCBC in $n^{O(k)}$ time.
    Hence, \MCBC is in {\XP} parameterized by $k$.
\end{proof}

\subsection{\NP-Completeness on Recursively Chordal Graphs}
A chordal graph that is $k$-sun-free for every $k \ge 4$ is called a \emph{recursively chordal graph}. 
In this section, we show that \MCBC is \NP-complete on recursively chordal graphs. We recall
the following definition.
\begin{definition}
[Perfect elimination ordering]
Let $G=(V,E)$ be an undirected graph and let $\sigma = (v_1,\dots,v_n)$ be an ordering of its vertices.
We say that $\sigma$ is a \emph{perfect elimination ordering} (PEO) of $G$ if, for every $i \in \{1,\dots,n\}$, 
the vertex $v_i$ is simplicial in the induced subgraph $G_i := G[\{v_i,v_{i+1},\dots,v_n\}]$, 
that is, $G_i[N_{G_i}(v_i)]$ is a clique.    
\end{definition}

\subsubsection{Reduction from Vertex Cover}
Let $(G,k)$ be an instance of \emph{Vertex Cover}, where $G=(V,E)$ is an undirected graph.
We assume that the vertex set and the edge set are ordered as
$V = \{v_1,\dots,v_n\}$ and $E = \{e_1,\dots,e_m\}$.
For an edge $\{v_p,v_q\}\in E$ with $p<q$, we sometimes write it as the ordered pair
$(v_p,v_q)\in E$.

\begin{description}
 \item[1. Subdivision of edges:]
 For each edge $e_i=(u,v)\in E$, we replace $e_i$ by a path of length~3 $(u,\; x_i,\; y_i,\; v)$.
 Let $E'$ denote the resulting edge set.
 We also define the two layers $S_1 := \{x_i \mid i=1,\dots,m\}, S_2 := \{y_i \mid i=1,\dots,m\}.$
 Clearly, we have $|E'| = 3m$. 

 \item[2. Connections between $S_1$ and $S_2$:]
 For every pair of indices $(i,l)$ with $l \ge i$, we add the edge
 between $x_i \in S_1$ and $y_l \in S_2$.

 \item[3. Making $V\cup S_1$ and $V\cup S_2$ cliques:]
 We add edges so that both $V\cup S_1$ and $V\cup S_2$ induce cliques.

 \item[4. Adding triangles:]
 For each edge $e=(u,v)\in E'$, we introduce a new vertex $t_e$ and add the
 edges so that $\{u,v,t_e\}$ induces a triangle $K_3$.
 Let $T := \{t_e \mid e\in E'\}$.

 \item[5. Adding stars:]
 For each $t_e\in T$, we create a star with $k+4m$ leaves, whose center is a
 new vertex $t'_e$, and we connect $t'_e$ to $t_e$.
 Let $V_C$ be the set of all such centers and let $V_L$ be the set of all
 leaves.
\end{description}
We denote by $\tilde G$ the graph obtained by the above construction.

\begin{lem}\label{lem:rc_maxclique}
Every maximal clique of $\tilde G$ is of one of the following types:
\begin{enumerate}[label=(\alph*)]
 \item each edge of a star introduced in Step~5,
 \item for each $e=(u,v)\in E'$, the triangle $\{u,v,t_e\}$,
 \item for each $i=1,2,\dots,m$, the set
       $V\cup \{x_1,\dots,x_i\}\cup \{y_i,\dots,y_m\}$.
\end{enumerate}
\end{lem}

\begin{proof}
It is straightforward to verify that all cliques of types~(a) and~(b) are
maximal.
Moreover, any clique that contains a vertex from $V_L$ or $V_C$ must be of
type~(a), and any clique that contains a vertex from $T$ must be of
type~(b).
Therefore, it suffices to analyze the maximal cliques in the induced subgraph
$\tilde G[V\cup S_1\cup S_2]$.

Since both $V\cup S_1$ and $V\cup S_2$ induce cliques, any maximal clique in
$\tilde G[V\cup S_1\cup S_2]$ must contain all vertices of $V$:
if $K\subseteq V\cup S_1\cup S_2$ is a clique and there exists a vertex
$v\in V\setminus K$, then $K\cup\{v\}$ is also a clique.
Hence, every maximal clique $K$ in $\tilde G[V\cup S_1\cup S_2]$ is of the
form $K = V\cup C$ for some maximal clique $C$ of $\tilde G[S_1\cup S_2]$.
Thus, it suffices to characterize the maximal cliques $C$ of $\tilde G[S_1\cup S_2]$.

Observe that $x_1\in S_1$ is adjacent to all vertices in $S_2$, and $y_m\in S_2$
is adjacent to all vertices in $S_1$.
This implies that every maximal clique $C$ in $\tilde G[S_1\cup S_2]$ satisfies
$C\cap S_1\neq\emptyset$.
Indeed, if $C\cap S_1=\emptyset$, then $C\subseteq S_2$, and hence
$C=S_2$ must hold; however, $S_2\cup\{x_1\}$ is also a clique, so $C$ would not
be maximal.

Since $C\cap S_1\neq\emptyset$, let $i$ be the largest index such that
$x_i\in C$.
Then we have $S_1\cap C=\{x_1,\dots,x_i\}$.
Every vertex $x_j$ with $1\le j\le i$ is adjacent to all vertices
$y_l$ with $l\ge i$, and $x_i$ is not adjacent to any of
$y_1,\dots,y_{i-1}$.
Consequently, the unique maximal clique $C$ containing $x_i$ is $C = \{x_1,\dots,x_i\}\cup\{y_i,\dots,y_m\}.$
Therefore, every maximal clique in $\tilde G[V\cup S_1\cup S_2]$ is of
type~(c), and the lemma follows. 
\end{proof}

\subsubsection{\NP-hardness}

\begin{lem}\label{lem:NPH_recursive}
The graph $G$ has a vertex cover of size $k$ (with $k < n$) if and only if
$\tilde G$ admits a 2-clique-coloring with exactly $k+4m$ black vertices.
\end{lem}

\begin{proof}
($\Rightarrow$)
Suppose that $G$ has a vertex cover $V'\subseteq V$ of size $k$.
We construct a set of black vertices $\hat V$ of size $k+4m$ and verify that it
yields a valid 2-clique-coloring of $\tilde G$.

First, we partition the edge set $E$ as follows.
For each oriented edge $e_i=(u,v)\in E$ (with $u<v$), define
$E^{(1)}_1 := \{(u,v)\in E \mid u\in V',\, v\notin V'\}, E^{(2)}_1 := \{(u,v)\in E \mid v\in V',\, u\notin V'\},$
and $E_2 := \{(u,v)\in E \mid \{u,v\}\subseteq V'\}.$ 
Since $V'$ is a vertex cover of $G$, every edge has at least one endpoint in
$V'$, so we have $E = E^{(1)}_1 \cup E^{(2)}_1 \cup E_2.$ Using this partition, we define
$S'_1 := \{x_i \in S_1 \mid e_i \in E^{(2)}_1\} \cup
          \{x_i \in S_1 \mid e_i \in E_2\},
  S'_2 := \{y_i \in S_2 \mid e_i \in E^{(1)}_1\}.$ 
Then, we have $|S'_1| + |S'_2|
   = |E^{(2)}_1| + |E_2| + |E^{(1)}_1|
   = |E|.$
Moreover, $V' \cup S'_1 \cup S'_2$ covers all edges in $E'$ obtained in
Step~1 of the reduction.
Now we define $\hat V := V' \cup V_C \cup S'_1 \cup S'_2.$
Since $|V'|=k$, $|V_C| = |T| = |E'| = 3m$, and $|S'_1|+|S'_2| = |E| = m$,
we obtain $|\hat V| = |V'| + |V_C| + |E| = k + 3m + m = k+4m.$

It remains to verify that $\hat V$ gives a valid 2-clique-coloring of
$\tilde G$.
The maximal cliques of $\tilde G$ have already been classified in
Lemma~\ref{lem:rc_maxclique}.

For cliques of type~(a), that is, the edges forming the stars introduced in
Step~5, each maximal clique has exactly one vertex in $V_C$ and one vertex in
$V_L\cup T$.
We color all vertices in $V_C$ black and all vertices in $V_L\cup T$ white.
Hence every such maximal clique contains both a black vertex and a white
vertex.

For cliques of type~(b), i.e., the triangles $\{u,v,t_e\}$ corresponding to
edges $e=(u,v)\in E'$, we color all vertices in $T$ white.
Since $V'\cup S'_1\cup S'_2$ covers all edges of $E'$, at least one of $u$ and
$v$ is black in each such triangle.
Thus each type~(b) triangle contains at least one black vertex and at least one
white vertex.

For cliques of type~(c), of the form
$V\cup\{x_1,\dots,x_i\}\cup\{y_i,\dots,y_m\}$,
we have $V'\subseteq V$ and $|V'|=k<n=|V|$, so $V$ contains at least one
black vertex and at least one white vertex.
Therefore, every maximal clique of type~(c) also contains both colors.
Altogether, $\hat V$ is a 2-clique-coloring of $\tilde G$ with $k+4m$ black
vertices.

\medskip
\noindent ($\Leftarrow$)
Conversely, suppose that $\tilde G$ admits a 2-clique-coloring in which the set
of black vertices $\check V$ has size $k+4m$.
We show that $G$ has a vertex cover of size at most $k$.

First, consider the stars introduced in Step~5.
If $V_C\setminus \check V\neq\emptyset$, then there exists a star center
$t'_e\in V_C$ that is colored white.
Since each leaf in $V_L$ is adjacent only to $t'_e$, every edge
$\{t'_e,\ell\}$ (with $\ell\in V_L$) is a maximal clique of size~2.
To avoid a monochromatic clique, all such leaves must be black.
In addition, the edge $\{t'_e,t_e\}$ is also a maximal clique of size~2, so
$t_e$ must be black as well.
Hence this single star already forces at least $k+4m+1$ black vertices,
contradicting $|\check V|=k+4m$.
Therefore all centers must be black, that is, $V_C\subseteq \check V.$

Moreover, for each $e\in E'$, the edge $\{t_e,t'_e\}$ is a maximal clique of
size~2.
Since $t'_e\in V_C$ is black for all $e$, each vertex $t_e\in T$ must be white in order to avoid an all-black maximal clique.
Similarly, every leaf in $V_L$ must be white, since each edge
$\{t'_e,\ell\}$ is a maximal clique and its center $t'_e$ is black.
We thus have  $(V_L\cup T)\cap \check V = \emptyset.$

Next, consider the triangles $\{u,v,t_e\}$ of type~(b).
All vertices in $T$ are white, so in each such triangle at least one of $u$ and
$v$ must be black.
If we restrict our attention to the subgraph
$G'=(V\cup S_1\cup S_2,E')$, this implies that $\check V\setminus V_C$ is a
vertex cover of $G'$, and hence $G'$ has a vertex cover of size
$|\check V|-|V_C| = (k+4m) - 3m = k+m.$

Now fix an original edge $e_i=\{u,v\}\in E$ and consider the corresponding
path $(u,x_i,y_i,v)$ in $G'$.
Since $\check V\setminus V_C$ is a vertex cover of $G'$, every edge of this
path has at least one endpoint in $\check V\setminus V_C$, so
$\bigl|\{u,x_i,y_i,v\}\cap (\check V\setminus V_C)\bigr| \;\ge\; 2.$
If $\bigl|\{u,x_i,y_i,v\}\cap (\check V\setminus V_C)\bigr|\;\ge\; 3,$
then $\check V\setminus V_C$ contains at least one of $u$ or $v$.
Otherwise, if $\bigl|\{u,x_i,y_i,v\}\cap (\check V\setminus V_C)\bigr| = 2$
and $\check V\setminus V_C$ contains neither $u$ nor $v$, then it must contain
both $x_i$ and $y_i$.
In this case, if we replace $x_i$ in $\check V$ by $u$, that is, we consider
$\check V' := \check V \cup \{u\}\setminus \{x_i\},$ 
then $\check V'$ still covers exactly the same edges of $G'$ as $\check V$.
Therefore, we may replace $\check V$ by $\check V'$ and assume that $u$ is
black.
By repeating this local modification whenever necessary, we obtain a set
$\check V$ such that, for every $e_i=\{u,v\}\in E$, $\check V\setminus V_C$ 
contains at least one of $u$ and $v$, and, for each $i$, it contains at least
one of $x_i$ and $y_i$.

Consequently, for each $i$, at least one of $x_i$ and $y_i$ belongs to
$\check V\setminus V_C$, so at least $m$ vertices of $\check V\setminus V_C$
lie in $S_1\cup S_2$.
Since $\check V\setminus V_C$ has size $k+m$, the set $\check V\setminus (V_C\cup S_1\cup S_2)$ 
has size at most $k+m - m = k$.
By construction, this set is a vertex cover of $G$, because for each edge
$e_i=\{u,v\}\in E$, at least one of $u$ and $v$ remains in
$\check V\setminus (V_C\cup S_1\cup S_2)$.
Thus $G$ has a vertex cover of size at most $k$, which completes the proof.
\end{proof}

\subsubsection{Recursive chordality}

\begin{lem}\label{lem:recursively_chordal}
The graph $\tilde G$ is recursively chordal.
\end{lem}

\begin{proof}
We first show that $\tilde G$ is chordal by exhibiting a perfect elimination
ordering (PEO).
Consider the vertex ordering $\pi = (V_L,\, V_C,\, T,\, x_m,x_{m-1},\dots,x_1,\, S_2,\, V),$
where, within each set, the vertices appear in the natural index order
(e.g., $V = (v_1,\dots,v_n)$, $S_2 = (y_1,\dots,y_m)$, and so on).
We claim that $\pi$ is a PEO of $\tilde G$.

We verify the simplicial property from the beginning of the ordering.
Every vertex in $V_L$ has degree~1, hence is simplicial.
After removing all vertices in $V_L$, every vertex in $V_C$ also has degree~1,
namely it is adjacent only to its corresponding vertex in $T$, and is therefore
simplicial.
After further removing all vertices in $V_C$, each vertex in $T$ has degree~2
and its two neighbors are adjacent (they form an edge of $E'$), so every vertex
in $T$ is simplicial as well.

Next we consider the vertices in $S_1$.
Fix $i\in\{1,\dots,m\}$.
In the ordering $\pi$, the vertex $x_i$ appears after all vertices of $V_L$,
$V_C$, $T$, and $\{x_m,\dots,x_{i+1}\}$, and before all vertices of
$\{x_{i-1},\dots,x_1\}$, $S_2$, and $V$.
Thus the neighbors of $x_i$ that appear \emph{after} $x_i$ in $\pi$ are
precisely $\{x_{i-1},\dots,x_1\}\;\cup\;\{y_i,\dots,y_m\}\;\cup\;V.$ 
By Lemma~\ref{lem:rc_maxclique}, this set is contained in the maximal clique $V\cup\{x_1,\dots,x_i\}\cup\{y_i,\dots,y_m\},$ 
so it induces a clique.
Hence, $x_i$ is simplicial in the induced subgraph consisting of vertices at or after $x_i$ in $\pi$.
After all the vertices in $S_1$ have been removed, the remaining induced subgraph
$\tilde G[S_2\cup V]$ is a clique by construction (both $V\cup S_1$ and $V\cup S_2$ were made cliques).
Therefore, every remaining vertex in $S_2\cup V$ is simplicial at the moment
it is eliminated.
We conclude that $\pi$ is a PEO of $\tilde G$, and hence $\tilde G$ is chordal, which also guarantees 2-clique colorability.

\medskip
We now show that $\tilde G$ is $k$-sun-free for every $k\ge 4$.
We recall the definition of a $k$-sun:
a $k$-sun consists of a clique $C_k = \{c_0,\dots,c_{k-1}\}$ and an independent set $I_k = \{s_0,\dots,s_{k-1}\},$ 
such that, for each $i\in\{0,\dots,k-1\}$ (indices taken modulo $k$),
the vertex $s_i$ is adjacent to precisely $c_i$ and $c_{i+1}$ within $C_k$.
We call the cycle $(c_0,\dots,c_{k-1})$ on $C_k$ the \emph{rim}, and we call
$s_i$ the \emph{outer vertex} of the edge $(c_i,c_{i+1})$.

Suppose for contradiction that $\tilde G$ contains a $k$-sun $(C_k,I_k)$ for
some $k\ge 4$.
We first determine which vertices of $\tilde G$ can lie in $I_k$ and in $C_k$.
Vertices in $V_L$ have degree~1, hence they cannot belong to $I_k$ (whose
vertices must have degree~2 on $C_k$) nor to $C_k$ (whose vertices must have
degree at least~2).
Since every vertex in $V_C$ is adjacent only to a vertex in $T$ and leaves in
$V_L$, the same reasoning shows that no vertex of $V_C$ can belong to $I_k$ or
$C_k$ either.
Thus it suffices to consider the induced subgraph $\tilde G[T\cup S_1\cup S_2\cup V].$
Every vertex in $T$ has degree~2 in $\tilde G[T\cup S_1\cup S_2\cup V]$ and is
adjacent to exactly two vertices that form an edge of $E'$.
In particular, no vertex of $T$ can belong to the clique $C_k$, so $C_k \subseteq S_1\cup S_2\cup V.$ 
Since $C_k$ is a clique in $\tilde G$, it must be contained in one of the
maximal cliques of type~(c) of Lemma~\ref{lem:rc_maxclique}, that is, there
exists some $i$ such that
$C_k \subseteq V\cup\{x_1,\dots,x_i\}\cup\{y_i,\dots,y_m\}.$
In particular, among the edges of $C_k$ that join a vertex in $S_1$ with a
vertex in $S_2$, at most one edge (namely $\{x_i,y_i\}$) is an edge of $E'$ and
is adjacent to a vertex in $T$.
Moreover, since $V\cup S_1$ and $V\cup S_2$ are cliques, the independence of
$I_k$ implies that $I_k$ contains at most one vertex from $S_1\cup V$ and at
most one vertex from $S_2\cup V$.
In addition, any vertex $v\in V$ is adjacent to all vertices of $C_k$ and
$|C_k|\ge 4$, so $v$ cannot have degree~2 on $C_k$ and therefore cannot belong
to $I_k$.
Thus $I_k\cap V = \emptyset,$
and $I_k$ contains at most one vertex from $S_1$ and at most one vertex from
$S_2$.

We now analyze the possible structures of $I_k$.
The only possibilities are:
\begin{description}
 \item[(1)] $I_k \subseteq T$,
 \item[(2-1)] $I_k \subseteq T\cup S_1$ and $|I_k\cap S_1|=1$,
 \item[(2-2)] $I_k \subseteq T\cup S_2$ and $|I_k\cap S_2|=1$,
 \item[(3)] $I_k \subseteq T\cup S_1\cup S_2$ and
            $|I_k\cap S_1| = |I_k\cap S_2| = 1$.
\end{description}

We consider these cases in turn.

\smallskip\noindent
\textbf{Case (1):} $I_k\subseteq T$.

In this case, for each $i$, the outer vertex $s_i$ is some $t_e\in T$, and the
edge $\{c_i,c_{i+1}\}$ of the rim must be the edge $e\in E'$ corresponding to
$t_e$.
Hence all edges of the rim lie in $E'$, and the rim is a cycle in the graph
$G'=(V\cup S_1\cup S_2,E')$.
Any such cycle uses at least two edges joining a vertex in $S_1$ and a vertex
in $S_2$.
On the other hand, as observed above, within $C_k$ there is at most one edge
between $S_1$ and $S_2$ that belongs to $E'$ and is adjacent to a vertex in
$T$.
This is a contradiction, so Case~(1) cannot occur.

\smallskip\noindent
\textbf{Case (2-1):} $I_k\subseteq T\cup S_1$ and $|I_k\cap S_1|=1$.

Let $x_i$ be the unique vertex in $I_k\cap S_1$.
We analyze the structure of $C_k$.

If $|C_k\cap (V\cup S_1)| \ge 3$, then since $V\cup S_1$ is a clique, $x_i$ is
adjacent to at least three vertices in $C_k$, contradicting the condition that
$x_i$ has degree~2 on $C_k$.
Thus $|C_k\cap (V\cup S_1)| \le 2$ holds. 

If $|C_k\cap (V\cup S_1)| \le 1$, then $|C_k\cap S_2|\ge k-1\ge 3$, and the rim
must contain at least two consecutive edges whose endpoints both belong to
$S_2$.
However, vertices in $T$ cannot be outer vertices of edges between two vertices
in $S_2$, so both of these edges would have to use $x_i$ as their outer
vertex, which is impossible since $I_k\cap S_1=\{x_i\}$.
Hence, this case cannot occur.

The remaining is the case $|C_k\cap (V\cup S_1)| = 2,\qquad |C_k\cap S_2|\ge k-2\ge 2.$ 
Let $C_k\cap (V\cup S_1)=\{a,b\}$.
Since $V\cup S_1$ is a clique, both $a$ and $b$ are adjacent to $x_i$, and one
of the edges $(a,b)$, $(a,x_i)$, or $(b,x_i)$ must lie on the rim.
In particular, the rim also contains an edge joining two vertices in $S_2$.
As before, no vertex in $T$ can be an outer vertex for an edge between two
vertices in $S_2$, and there is only one vertex $x_i$ in $I_k\cap S_1$, so the
degree~2 condition on outer vertices cannot be satisfied.
Thus Case~(2-1) is impossible.
By symmetry, Case~(2-2) is impossible as well.

\smallskip\noindent
\textbf{Case (3):} $I_k\subseteq T\cup S_1\cup S_2$ and
$|I_k\cap S_1| = |I_k\cap S_2| = 1$.

Let $x_i$ be the unique vertex in $I_k\cap S_1$ and $y_j$ be the unique vertex
in $I_k\cap S_2$.
As before, since $V\cup S_1$ is a clique and $x_i$ has degree~2 on $C_k$, we
must have $|C_k\cap (V\cup S_1)| \le 2,$ 
and similarly $|C_k\cap (V\cup S_2)| \le 2.$
Combining these inequalities with $k\ge 4$, we see that the only possible
configuration is
   $C_k\cap V = \emptyset,
  |C_k\cap S_1| = 2,
  |C_k\cap S_2| = 2,$ 
that is, $k=4$ and $C_k$ consists of two vertices in $S_1$ and two vertices in
$S_2$.

In this case, the rim contains at least two edges joining a vertex in $S_1$ and
a vertex in $S_2$.
However, as noted above, $C_k$ contains at most one edge of this type that
belongs to $E'$ and is adjacent to a vertex in $T$.
Therefore, the degree~2 condition on the outer vertices cannot be satisfied in
Case~(3) either.

In all cases, we obtain a contradiction.
Hence $\tilde G$ does not contain any $k$-sun for $k\ge 4$, and therefore
$\tilde G$ is recursively chordal.
\end{proof}

From \cref{lem:NPH_recursive,lem:recursively_chordal}, the following holds. 
\begin{thm}\label{thm:recursively_chordal}
\MCBC is \NP-complete even on recursively chordal graphs, i.e., chordal graphs that are $k$-sun-free for all $k \ge 4$.
\end{thm}

\section{Polynomially Solvable Cases}\label{sec:P}
\subsection{Subclasses of Split Graphs}
In this section, we study subclasses of split graphs for which the minimum black 2-clique coloring problem can be solved in polynomial time.

We first observe the structure of optimal solutions on a split graph $G=(K\cup I,E)$.

\begin{lem}\label{lem:IB}
Let $B$ be an optimal solution of \MCBC on a split graph $G=(K\cup I,E)$, and let $I_B = B\cap I$.
Then, the following hold.
\begin{enumerate}[label=(\arabic*)]
 \item For every $x\in I_B$, the closed neighborhood $N[x]$ is the unique maximal clique containing $x$, and we have $B\cap N[x]=\{x\}$.
 \item For any distinct vertices $x,y\in I_B$, if $\max(d(x),d(y))\ge 2$ then $N(x)\cap N(y)=\emptyset$.
\end{enumerate}
\end{lem}

\begin{proof}
\noindent 
(1) By the definition of split graphs, for every $x\in I_B$, $N[x]$ is the unique maximal clique containing $x$.
Since $B$ is a 2-clique coloring, $N[x]$ contains at least one white vertex.
If $N(x)$ contained a black vertex, then after recoloring $x$ to white, the unique maximal clique $N[x]$ containing $x$ would still contain both a white and a black vertex. This contradicts the optimality of $B$, so $N(x)$ contains no black vertex.
Hence $B\cap N[x]=\{x\}$.

\noindent 
(2) We prove this by contradiction.
Without loss of generality, assume $d(x)\ge 2$ and suppose a vertex $v \in N(x)\cap N(y)$ exists.
Define $I_B^v = \{z\in I_B \mid v \in N(z)\}$ and $I_{\bar B}^v = \{z\in I\setminus B \mid v \in N(z)\}$, so thus $x,y\in I_B^v$ and $|I_B^v|\ge 2$.
Since $d(x)\ge 2$, there exists a vertex $u\in N(x)\setminus \{v\}$, and by (1) both $u$ and $v$ are white.
Now consider the coloring $B'$ obtained from $B$ by recoloring all vertices in $I_B^v$ to white and recoloring $v$ to black.
For any $z\in I_{B}^v$, the vertex $v$ has become the unique black in the unique maximal clique $N[z]$ containing $z$, while $z$ has become white, so this modification preserves the bicolor property of $N[z]$.
Moreover, since $K$ contains $u$ (white) and $v$ (black), $K$ also remains bicolored.
Finally, for any $z\in I_{\bar B}^v$, the maximal clique $N[z]$ containing $z$ is still bicolored because $z$ is white and $v$ has become black.
Thus, $B'$ is also a 2-clique coloring.
On the other hand, the number of black vertices strictly decreases, since
$|B'|=|B|-|I_B^v|+1\le |B|-1$,
so $|B'|<|B|$.
This contradicts the optimality of $B$. 
\end{proof}

\begin{lem}
\label{lem:push-from-I-no-pendant}
Let $G=(K\cup I,E)$ be a split graph and let $B\subseteq K\cup I$ be a minimum-black 2-clique coloring such that $B\cap I\neq \emptyset$.
Then, for any vertex $x\in B\cap I$ with degree at least $2$ and any vertex $c \in N(x)$, the set $B' := B\setminus \{x\}\cup \{c\}$ is also a minimum-black 2-clique coloring of $G$.
\end{lem}

\begin{proof}
We see the change from $B$ to $B'$.
By \cref{lem:IB} (2), for every two distinct $x, y\in B\cap I$ with $d(x)\ge 2$, we have $N(x)\cap N(y)=\emptyset$.
That is, the only maximal cliques possibly affected by the change from $B$ to $B'$ are $N[x]$, the clique $K$, and maximal cliques $N[y]$ with $y\in I\setminus B$ such that $c\in N(y)$.

For the maximal clique $N[x]$, note that under $B$ the only black vertex in $N[x]$ is $x$, and since $d(x)\ge 2$, $N[x]$ contains at least two white vertices, say $c$ and $c'$.
In $B'$, $x$ and $c'$ are white and $c$ is black, so $N[x]$ remains bicolored.
For the clique $K$, $B'$ contains the white vertex $c'$ and the black vertex $c$, so $K$ also remains bicolored.
Finally, for any $y\in I\setminus B$ with $c\in N(y)$, the vertex $c$ is changed from white to black, while $y$ itself is white, so the maximal clique $N[y]$ containing $y$ remains bicolored.
Therefore, $B'$ is again a 2-clique coloring of $G$.

Since $|B'|=|B\setminus \{x\}\cup \{c\}|=|B|-1+1=|B|$, the number of black vertices does not increase, and by the optimality of $B$ we conclude that $B'$ is also a minimum-black 2-clique coloring of $G$.
\end{proof}

By repeatedly applying this argument, we obtain the following corollary.

\begin{corollary}
\label{cor:no-pendant-all-K}
Let $G=(K\cup I,E)$ be a split graph.
There exists a minimum-black 2-clique coloring $B$ such that $B \cap \{x\in I \mid d(x)\ge 2\}=\emptyset$.
\end{corollary}

A vertex of degree one is called a \emph{pendant vertex}, and the edge incident to a pendant vertex is called a \emph{pendant edge}. 
We now focus on pendant vertices in $I$.

\begin{definition}
\label{def:pendant-Gprime}
Let $G=(K\cup I,E)$ be a split graph.
For each $v\in K$, define its pendant set by $P(v) \;:=\; \{\,u\in I \mid N(u)=\{v\}\,\}$. 
Furthermore, for each $v\in K$ we define $c(v) \;:=\; |P(v)|$.
\end{definition}

\begin{lem}\label{lem:almost-no-I}
Let $G=(K\cup I,E)$ be a split graph and suppose that there exists a vertex $\tilde v\in K$ with $c(\tilde v)=0$.
Then, there exists a minimum-black 2-clique coloring $B$ such that $\{v\in K\mid c(v)>0 \}\subseteq B.$
\end{lem}

\begin{proof}
Consider a coloring $B$ as given by \cref{cor:no-pendant-all-K}. Then, $\forall x\in B\cap I: d(x)=1$ holds. 
If $B\cap I=\emptyset$, then the statement is trivially true.
So assume $B\cap I\neq \emptyset$.
Recolor every pendant vertex in $I\cap B$ to white and recolor its neighbor in $K$ to black.
After this operation, we obtain a 2-clique coloring (denoted again by $B$) that satisfies $\{v\in K\mid c(v)>0 \}\subseteq B$.
This recoloring does not break the bicolor property of a maximal clique forming $N[x]$ for an $x$, and the number of black vertices does not increase. Thus, we need to be careful only about $K$'s bicolor property. 

We now show that this operation never results in $K\subseteq B$.
Let $X=\{x\in I\mid \tilde v\in N(x)\}.$  By $c(\tilde v)=0$, every vertex $x\in X$ has degree at least $2$.
If after the recoloring all vertices of $K$ were black, then recoloring $v^*$ from black to white would decrease the number of black vertices by one.
For any $x\in X$, the maximal clique $N[x]$ would still be bicolored, and $K$ would also remain bicolored.
Hence, this recoloring would also yield a 2-clique coloring, contradicting the optimality of the original coloring $B$.
Hence, $K\subseteq B$ cannot occur after the operation. 
\end{proof}

We next consider the case in which such $\tilde v$ does not exist, which includes the following situation.

\begin{lem}\label{lem:all-pendant}
Let $G=(K\cup I,E)$ be a split graph in which every vertex $v\in K$ satisfies $c(v)\ge 1$.
Then, the size of any minimum-black 2-clique coloring $B$ is $\min \{c(v)\mid v\in K\}+|K|-1.$
\end{lem}

\begin{proof}
We first show that $\min \{c(v)\mid v\in K\}+|K|-1$ is an upper bound on the optimal value.
Let $v^*$ be a vertex in $K$ that attains $\min \{c(v)\mid v\in K\}$.
Define $B = K \setminus \{v^*\}\cup P(v^*).$ Then, $|B|=\min \{c(v)\mid v\in K\}+|K|-1$.
In this coloring $B$, all vertices in $K$ except $v^*$ and all vertices in $P(v^*)$ are black, and all other vertices ($v^*$ and $I\setminus P(v^*)$) are white.
Hence the maximal clique $K$, each maximal clique $N[x]$ for $x\in I\setminus P(v^*)$, and each maximal clique $\{x,v^*\}$ for $x\in P(v^*)$ all contain both colors.
Thus $\min \{c(v)\mid v\in K\}+|K|-1$ is an upper bound on the optimal value.

We next show that this is also a lower bound.
Every pendant edge forms a maximal clique, so any optimal solution $B^*$ must bicolor all pendant edges.
Let $K_{B^*}=B^*\cap K$.
In order to bicolor all pendant edges, that is, $\bigcup_{v\in K\setminus K_{B^*}}\{\{v,x\}\mid x\in P(v)\}$, we must have $\bigcup_{v\in K\setminus K_{B^*}}P(v)\subseteq B^*$. Since the sets $P(v)$ are pairwise disjoint, we obtain
\[
 \left|\bigcup_{v\in K\setminus K_{B^*}}P(v)\right|
 = \sum_{v\in K\setminus K_{B^*}}|P(v)|
 = \sum_{v\in K\setminus K_{B^*}}c(v).
\]
Therefore
\[
 |B^*|\ge |K_{B^*}|+\sum_{v\in K\setminus K_{B^*}}|P(v)|
           = |K_{B^*}| + \sum_{v\in K\setminus K_{B^*}}c(v).
\]
Since $c(v)\ge 1$ for all $v\in K$ and $K\setminus B^*\neq \emptyset$, we have $|K_{B^*}|=\sum_{v\in K_{B^*}}1$, and hence
\begin{align*}
 |K_{B^*}| + \sum_{v\in K\setminus K_{B^*}}c(v)
 &= \sum_{v\in K_{B^*}}1 + \sum_{v\in K\setminus K_{B^*}}c(v) \\
 &\ge \sum_{v\in K\setminus \{v'\}} 1 + c(v')
   \quad (\text{for some } v'\in K\setminus K_{B^*})\\
 &\ge \sum_{v\in K\setminus \{v^*\}} 1 + c(v^*) \\
 &= |K|-1+c(v^*).
\end{align*}
This shows that $|B^*|\ge |K|-1+c(v^*)$, so the claimed expression is a lower bound on the optimal value. 
\end{proof}

By \cref{lem:all-pendant}, for any split graph in which every vertex of $K$ has pendant neighbors, an optimal solution can be obtained in linear time.
Therefore, in what follows we consider split graphs that contain at least one vertex $v\in K$ with $c(v)=0$.
For such graphs we have the following lemma.

\begin{lem}
\label{lem:shrink}
Let $G=(K\cup I,E)$ be a split graph having a vertex $v\in K$ with $c(v)=0$.
Define $K'=\{v\in K\mid c(v)>0 \}, I'=I\cap \bigcup_{v\in K'}N(v),$ and let $\bar{G}=G[(K\setminus K')\cup (I\setminus I')].$
Let $\bar{B}$ be an optimal solution of \MCBC on $\bar{G}$ that does not contain any vertex in $I\setminus I'$.
Then $B=\bar{B}\cup K'$ is an optimal solution of \MCBC on $G$.
\end{lem}

\begin{proof}
We first verify that $B=\bar{B}\cup K'$ is a 2-clique coloring of $G$.
Since $B\cap I=\emptyset$ and $\bar{B}\subseteq K\setminus K'$ is a 2-clique coloring of $\bar{G}$, we have $0<|\bar{B}|<|K\setminus K'|=|K|-|K'|.$ 

The set of vertices in $I$ adjacent to some vertex in $K'$ is exactly $I'$.
Because $K'\subseteq B$ and $B\cap I'=\emptyset$, every edge with one endpoint in $I'$ and the other in $K'$ is bicolored, and hence every maximal clique containing such an edge satisfies the bicolor property.
Every other maximal clique of $G$ is either a maximal clique of $\bar{G}$ consisting of vertices in $K\setminus K'$ and $I\setminus I'$, or the clique $K$ itself.
The former are bicolored since $\bar{B}$ is a 2-clique coloring of $\bar{G}$.
The clique $K$ is also bicolored because the maximal clique $K\setminus K'$ of $\bar{G}$ is bicolored and $0<|\bar{B}|<|K\setminus K'|$.
Thus, every maximal clique of $G$ contains both a white and a black vertex, and $B$ is a 2-clique coloring of $G$.

We next show, by contradiction, that there is no 2-clique coloring of $G$ with fewer black vertices than $B$.
Suppose that such a coloring exists and denote it by $\tilde B$, so $|\tilde B|<|B|$.
By \cref{lem:almost-no-I}, we may assume that $\tilde B$ satisfies $K'\subseteq \tilde B$ and $\tilde B\cap I=\emptyset$.
Let $B' := \tilde B\setminus K'.$ 
Every maximal clique of $G$ that does not contain a vertex in $K'$ has a nonempty intersection with $B'$.
Such maximal cliques contain vertices in $I\setminus I'$.
Moreover, $0<|B'|=|\tilde B|-|K'|<|B|-|K'|=|\bar{B}|<|K|-|K'|,$ 
so $B'$ also bicolors the maximal clique $K\setminus K'$ of $\bar{G}$.
Therefore, $B'$ is a 2-clique coloring of $\bar{G}$.
This contradicts the optimality of $\bar{B}$ on $\bar{G}$.
Hence $B$ is an optimal solution of \MCBC on $G$. 
\end{proof}

By \cref{lem:all-pendant,lem:shrink}, to solve \MCBC on split graphs, it is sufficient to solve the problem on split graphs without pendant vertices.

\begin{definition}[Minimum Clique Transversal (MCT)]
Let $G=(V,E)$ be a simple undirected graph.
A vertex set $T\subseteq V$ is called a \emph{clique transversal} of $G$ if it intersects every maximal clique of $G$, that is, for the family $\mathcal{C}$ of maximal cliques of $G$ we have $\forall C\in \mathcal{C}: T\cap C\neq \emptyset.$
The \emph{clique transversal number} of $G$ is defined by $\tau(G)\ :=\ \min\{\,|T| \mid T\in \mathcal{T}\},$  where
$\mathcal T=\{T\subseteq V\mid \forall C\in \mathcal{C}: T\cap C\neq \emptyset\}.$
The problem \textsc{Minimum Clique Transversal} takes a graph $G$ as input and asks to compute $\tau(G)$ (and, if necessary, to output a clique transversal $T$ with $|T|=\tau(G)$).
Such a set $T$ is called a \emph{minimum clique transversal}.
\end{definition}

By definition, a set of black vertices $B$ is a 2-clique coloring if and only if both $B$ and $(K\cup I)\setminus B$ are clique transversals of $G$.
Therefore the optimal value of \MCBC on $G$ is at least $\tau(G)$.
Based on this observation we prove the following lemma.

\begin{lem}
\label{lem:no-pendant}
Let $G=(K\cup I,E)$ be a split graph without pendant vertices.
Then there exists a minimum clique transversal $T$ of $G$ with $T\cap I=\emptyset$, and any such $T$ is also a minimum-black 2-clique coloring.
\end{lem}

\begin{proof}
We first show that there exists a minimum clique transversal $T$ of $G$ with $T\cap I=\emptyset$.
Let $T$ be any minimum clique transversal of $G$.
If $T\cap I=\emptyset$, then $T$ already satisfies the condition.
Otherwise, assume $T\cap I\neq \emptyset$.
For any $x\in T\cap I$, the only maximal clique of $G$ containing $x$ is $N[x]$, and by the minimality of $T$ we have $N(x)\cap T=\emptyset$.
Hence, if we replace $x$ by some vertex $v\in N[x]$ and define $T' := T\setminus \{x\}\cup \{v\},$ then $T'$ is also a minimum clique transversal of $G$.
By repeatedly applying this replacement, we obtain a minimum clique transversal $T^*$ of the same size as $T$ such that $T^*\cap I=\emptyset$.

We now show that when we regard $T^*$ as the set of black vertices, it is a minimum-black 2-clique coloring.
The maximal cliques of a split graph are the clique $K$ and the cliques $N[x]$ for $x\in I$.
Since $T^*$ intersects every maximal clique and $x\notin T^*$ for all $x\in I$, the maximal clique $N[x]$ contains both $x$ and a vertex in $T^*\cap N(x)$, so it is bicolored.
It remains to check the bicolor property of $K$.

We prove this by contradiction.
Assume that $K=T^*$. Fix a vertex $v\in K$ and define
$I^v=\{x\in I\mid v\in N(x)\}.$
Each vertex $x\in I^v$ corresponds to the maximal clique $N[x]$ that contains $v$.
Now consider recoloring $v$ from black to white, that is, replacing $T^*$ by $T^*\setminus \{v\}$.
Since every vertex in $I$ has degree at least $2$, for each $x\in I^v$ we have $(N(x)\setminus \{v\})\cap (K\setminus \{v\}) \neq \emptyset,$ so $T^*\setminus \{v\}$ still intersects every maximal clique $N[x]$ with $x\in I^v$, and it obviously intersects every other maximal clique as well.
Thus $T^*\setminus \{v\}$ is also a clique transversal of $G$, which contradicts the minimality of $T^*$.
Therefore $K\setminus T^*\neq\emptyset$, so $K$ is bicolored and $T^*$ is a 2-clique coloring of $G$.

Since $T^*$ is a clique transversal and $(K\cup I)\setminus T^*$ is also a clique transversal, the number of black vertices in $T^*$ is at least $\tau(G)$ and at most the optimal value of \MCBC on $G$.
Combining this with the inequality $\mathrm{opt}(\MCBC) \ge \tau(G)$, we conclude that $T^*$ is a minimum-black 2-clique coloring. 
\end{proof}

By \cref{lem:no-pendant}, in order to solve \MCBC on a split graph without pendant vertices, it suffices to compute a minimum clique transversal.

\begin{thm}
\label{thm:sc-split-poly}
If a minimum clique transversal of a split graph $G=(K\cup I,E)$ without pendant vertices
can be found in polynomial time, then \MCBC on $G$ is solvable in polynomial time.
\end{thm}

The problem of computing a minimum clique transversal in split graphs is \NP-complete, but for dually chordal graphs it is known to be solvable in linear time~\cite{DBLP:journals/siamdm/BrandstadtCD97}.
Graphs that are both dually chordal and chordal are known as doubly chordal graphs, so for doubly chordal split graphs, a minimum clique transversal can be computed in polynomial time.
Note that doubly chordal graphs form a graph class that contains all strongly chordal graphs. 

\begin{corollary}\label{cor:splitdc}
 \MCBC on doubly chordal split graphs can be solved in linear time.   
\end{corollary}

\subsection{Totally unimodular graphs}

In this section, we show that \MCBC can be solved in polynomial time on totally unimodular graphs (defined in the next paragraph).
This graph class is contained in the class of perfect graphs and includes several important subclasses such as bipartite graphs and interval graphs. The polynomial-time solvability is derived from their favorable linear programming properties.

Total unimodularity of a graph is defined using its clique matrices.
A \emph{clique matrix} of a graph $G$ is a matrix $A$ obtained by naming all maximal cliques of $G$ as $C_1, \dots, C_k$ and the vertices as $v_1, \dots, v_n$ (both in arbitrary order) and letting $A$ be the $k \times n$ matrix with
\begin{align*}
    A_{i, j} = \begin{cases}
        1 & (v_j \in C_i),\\
        0 & (\text{otherwise}).
    \end{cases}
\end{align*}
A matrix $A$ is \emph{totally unimodular} if the determinant of every induced square submatrix is in $\{-1, 0, 1\}$.
A graph $G$ is \emph{totally unimodular} if every clique matrix of $G$ is totally unimodular.

\begin{thm}\label{thm:tu}
    If the graph $G$ is totally unimodular, \MCBC can be solved in polynomial time.
\end{thm}

\begin{proof}
    Let $v_1, v_2, \ldots, v_n$ be the vertices of the graph $G$ and $C_1, C_2, \ldots, C_m$ be the maximal cliques of $G$.
    Then, $\MCBC$ can be formulated as the following integer linear programming problem: 
    \begin{align}
        \text{minimize} \quad   & \sum_{j=1}^{n} x_j                                                       \\
        \text{subject to} \quad & 1 \leq \sum_{v_j \in C_i} x_j \leq |C_i| - 1 \quad (i = 1, 2, \ldots, m) \\
                            & x_j \in \set{0, 1} \quad (j = 1, 2, \ldots, n).
    \end{align}
    This integer linear program can be constructed in polynomial time, since $G$ has $O(n^2)$ maximal cliques~\cite[Theorem 21.4]{DBLP:books/daglib/0090562}, which can be enumerated in polynomial time~\cite{DBLP:journals/siamcomp/TsukiyamaIAS77}.
    
    Let $A \in \{0, 1\}^{m \times n}$ be a clique matrix of $G$.
    Then, the relaxed linear programming can be written as 
    \begin{align*}
        \text{minimize} \quad   & \sum_{j=1}^{n} x_j \\
        \text{subject to} \quad & \mathbf{1}_m \leq A\mathbf{x} \leq A\mathbf{1}_n - \mathbf{1}_m \quad \\
                                & \mathbf{0}_n \leq \mathbf{x} \leq \mathbf{1}_n,
    \end{align*}
    where $\mathbf{x} = (x_1, \dots, x_n)^{\top}$, and $\mathbf{1}_r$ and $\mathbf{0}_r$ denote the all-ones and all-zeros vectors of dimension $r$, respectively.
    
    Since $G$ is totally unimodular, its clique matrix $A$ is totally unimodular.
    Since all the bounds are integral, \cite[Theorem 2]{DBLP:books/daglib/p/HoffmanK10} implies that every vertex of the feasible polytope is integral.
    As the polytope is nonempty and bounded, the linear program has an integral optimal vertex $x^*$.
    Moreover, the bounds $\mathbf{0}_n \leq x^* \leq \mathbf{1}_n$ imply that $x^* \in \{0, 1\}^n$.
    Such an optimal vertex can be found in polynomial time using polynomial-time linear programming algorithms~\cite{DBLP:books/daglib/0090562}.
    Therefore, \MCBC can be solved in polynomial time. 
\end{proof}

Since interval graphs are totally unimodular~\cite{fulkerson1965incidence}, the following corollary follows.

\begin{corollary}\label{cor:interval}
    If $G$ is an interval graph, \MCBC can be solved in polynomial time.
\end{corollary}

\section{Exact Exponential-time Algorithms}\label{sec:exact}
In this section, we give an exact exponential-time algorithm for \MCBC. 
The key observation is that, after a single preprocessing step over all vertex subsets, the feasibility of a 2-clique-coloring for any fixed black set can be tested by two table lookups.  This allows us to evaluate every candidate black set in constant time and obtain an overall running time of $O^*(2^n)$.

\paragraph{Preprocessing}
We first enumerate all maximal cliques of $G$ using a suitable algorithm. 
For example, the Bron–Kerbosch algorithm with pivoting enumerates all maximal cliques in $O^*(3^{n/3})$ time~\cite{DBLP:journals/tcs/TomitaTT06}.
Let $\mathcal{C} = \{C_1,\dots,C_M\}$ be the family of maximal cliques.

Next, we prepare an array for function $A$ indexed by vertex subsets: for each $S \subseteq V$ set
\[
A(S) \;=\; \begin{cases}
1 & \text{if } S \in \mathcal{C},\\
0 & \text{otherwise.}
\end{cases}
\]
We then define $F(S)=\sum_{S'\subseteq S} A(S')$, which represents the number of maximal cliques contained in $G[S]$. 
The values of function $F$ for all subsets $S \subseteq V$ can be computed by applying the subset zeta transform to $A$. 
Note that a subset $S$ contains no maximal clique if and only if $F(S)=0$.
The transform runs in $O(n2^n)$ time and uses $O(2^n)$ space (see e.g., \cite{DBLP:conf/stoc/BjorklundHKK07,DBLP:series/txtcs/FominK10}).

\paragraph{Per-black-set evaluation (minimum-black 2-clique-coloring)}
Let $B\subseteq V$ be the set of black vertices and let $W = V\setminus B$ be the set of white vertices.

The constraint ``every maximal clique is non-monochromatic'' is equivalent to requiring that, for every maximal clique $C\in\mathcal{C}$, $C$ is not all black, and $C$ is not all white.

In other words, there must be no maximal clique contained in $B$ and no maximal clique contained in $W$.
Since $F(S)$ counts the maximal cliques contained in $S$, this is exactly the condition: $F(B) = 0$ and 
$F(W) = F(V\setminus B) = 0$. Thus, for a given candidate black set $B$, the feasibility of a 2-clique-coloring with white set $W = V\setminus B$ can be checked in constant time using two table lookups:
\begin{itemize}
    \item if $F(B) > 0$ or $F(V\setminus B) > 0$, then $B$ is infeasible;
    \item otherwise, $B$ is feasible, and its objective value is simply $|B|$.
\end{itemize}
We scan all $2^n$ subsets $B\subseteq V$, discard infeasible ones using the above test, and among the feasible sets choose one of minimum cardinality.

\paragraph{Running time}
The preprocessing consists of enumerating maximal-clique in $O^*(3^{n/3})$ time (as above), and one subset zeta transform on $A$ to obtain $F$ in $O(n2^n)$ time. This takes $O^*(3^{n/3}) + O(n2^n) = O(n2^n)$ time and $O(2^n)$ space in total.
After preprocessing, we can find a minimum-cost feasible black set by scanning all entries of the table, 
which takes $O(2^n)$ additional time.
Hence, the overall running time is $O(n2^n)$ and the space usage is $O(2^n)$, that is, the algorithm runs in $O^*(2^n)$ time.

\begin{thm}
\MCBC for a graph of order $n$ can be solved in $O^*(2^n)$ time.   
\end{thm}

\section{FPT Algorithms}\label{sec:fpt}
\subsection{Fixed-parameter tractability with clique-width}\label{sec:fpt-cw}
We first mention that the condition of 2-clique coloring can be expressed by an MSO$_1$ formula. 
Let $X\subseteq V$ denote the set of vertices that are colored \emph{black}.
We use MSO$_1$ (monadic second-order logic with set quantification over vertices) and the following syntactic sugar for readability: $\edg(u,v)$ represents whether the vertices \(u,v\) are adjacent, and ``$u\in C$'' represents whether the vertex \(u\) belongs to the set \(C\). We then define auxiliary predicates for cliques and maximality.
\begin{align*}
\clq(C) & := \forall u\forall v\;\bigl((u\in C\wedge v\in C\wedge u\neq v)\rightarrow \edg(u,v)\bigr), \\ 
\mxml(C) & := \forall w\;\bigl(w\notin C\rightarrow \exists u\in C\ \neg\edg(u,w)\bigr), \\ 
\mclq(C) & := \mxml(C) \wedge \clq(C)
\end{align*}
Here maximal cliques are understood to be nonempty; in particular, the
empty graph has optimum zero and can be handled separately.
Using these predicates, the property ``$X$ is the set of black vertices
of a valid 2-clique-coloring'' is expressed by the MSO$_1$ formula
\[
\varphi(X):=
\forall C\;\Bigl(\mclq(C)\Longrightarrow
  \bigl(\exists u\in C\;(u\in X)\wedge
        \exists v\in C\;(v\notin X)\bigr)\Bigr),
\]
whose length is constant. Since \MCBC is formulated as
\[
\mathrm{MinOne}(G):=
\min\{\,|X|\mid X\subseteq V,\ G\models\varphi(X)\,\},
\]
the optimization meta-theorem of Courcelle, Makowsky, and
Rotics~\cite{DBLP:journals/mst/CourcelleMR00} yields an FPT algorithm when
a $k$-expression tree is supplied, with parameter $k$.
Here and below, $\cw$ denotes the clique-width of the input graph $G$.
An expression using exactly $\cw$ labels is not needed: the approximation
algorithm of Oum~\cite{DBLP:journals/talg/Oum08} constructs, in FPT time
parameterized by $\cw$, a $k$-expression tree with
$\cw\le k\le 8^{\cw}-1$.
Combining these two algorithms gives the following theorem without
requiring an expression tree as part of the input.

\begin{thm}\label{thm:fpt-cw}
\MCBC is FPT with respect to the clique-width of $G$.
\end{thm}

\subsection{A single-exponential algorithm parameterized by modular-width}
\label{sec:fpt-mw}

The meta-theorem in the previous subsection establishes fixed-parameter
tractability with respect to clique-width, but does not provide the
single-exponential bound sought here. We now present an explicit dynamic
programming algorithm parameterized by modular-width. 
The algorithm is a dynamic programming algorithm on a modular decomposition tree, 
which maintains four states at each node. The running time is $O^*(3^{\mw(G)})$. 
The key observation is that the maximal cliques of a graph obtained by substitution are determined by the maximal cliques of its quotient graph and those of its children.

\subsubsection{Modular decomposition and maximal cliques under substitution}

A nonempty vertex set $M$ of a graph $F$ is a \emph{module} if every
vertex outside $M$ is adjacent to either all or none of the vertices of
$M$. Let $H$ be a graph on $[r]=\{1,\ldots,r\}$, and let
$F_1,\ldots,F_r$ be pairwise vertex-disjoint, nonempty graphs.
The \emph{substitution} $H(F_1,\ldots,F_r)$ is obtained from their
disjoint union by adding all edges between $V(F_i)$ and $V(F_j)$ exactly
when $\{i,j\}\in E(H)$. In particular, each $V(F_i)$ is a module of the
resulting graph.

We use the standard modular decomposition of $G$. Its leaves correspond
to the vertices of $G$. For a node $X$, let $G_X$ denote the subgraph of
$G$ induced by the leaves below $X$. If an internal node $X$ has children
$X_1,\ldots,X_r$, then $G_X=H_X(G_{X_1},\ldots,G_{X_r}),$
where $H_X$ is the \emph{quotient graph} of $X$. Each internal node has
at least two children and is of one of the following types: a
\emph{parallel node}, for which $H_X$ is edgeless; a \emph{series node},
for which $H_X$ is complete; or a \emph{prime node}, for which $H_X$ has
no modules other than singletons and its entire vertex set.
The \emph{modular-width} $\mw(G)$ is the maximum number of
children of a prime node; we set it to zero if there is no prime node.
The number of children of a parallel or series node is not bounded by
modular-width. This is the convention that treats disjoint union and
complete join separately from general substitution. A modular
decomposition attaining this width can be computed in polynomial
time~\cite{DBLP:conf/iwpec/GajarskyLO13}.

For a nonempty graph $F$, let $\mathcal C(F)$ denote its family of
maximal cliques. We use the following structural observation.

\begin{lem}
\label{lem:mw-substitution}
Let $F=H(F_1,\ldots,F_r)$, where every $F_i$ is nonempty. A set $K$ is a
maximal clique of $F$ if and only if there exist a maximal clique
$C\in\mathcal C(H)$ and maximal cliques $K_i\in\mathcal C(F_i)$ for all
$i\in C$ such that $K=\bigcup_{i\in C}K_i.$
\end{lem}

\begin{proof}
Suppose first that $K$ is a maximal clique of $F$, and let
$C=\{i\in[r]\mid K\cap V(F_i)\neq\emptyset\}$. The definition of
substitution implies that $C$ is a clique of $H$. For every $i\in C$,
the set $K_i=K\cap V(F_i)$ must be a maximal clique of $F_i$; otherwise,
a vertex extending $K_i$ in $F_i$ would also extend $K$ in $F$.
Moreover, if $C$ were not maximal in $H$, there would be some
$j\notin C$ adjacent to every vertex of $C$. Any vertex of the nonempty
graph $F_j$ would then extend $K$, a contradiction.

Conversely, suppose that $C\in\mathcal C(H)$ and that
$K_i\in\mathcal C(F_i)$ for each $i\in C$. Their union $K$ is a clique
by the definition of substitution. A vertex in $V(F_i)\setminus K_i$
with $i\in C$ cannot extend $K$, since $K_i$ is maximal in $F_i$.
For $j\notin C$, maximality of $C$ implies that $j$ is nonadjacent to
some $i\in C$. Thus no vertex of $F_j$ is adjacent to every vertex of
the nonempty set $K_i$. Consequently, no vertex outside $K$ can extend
it, so $K$ is maximal in $F$.
\end{proof}

\subsubsection{Four-type states}

Our algorithm is a bottom-up dynamic program on the modular
decomposition tree of $G$.
Recall that each node $X$ corresponds to the subgraph $G_X$ induced
by the leaves of the subtree rooted at $X$.
At each node, we maintain a table that records the minimum cost of
a black/white coloring of $G_X$ subject to each of a fixed set of
conditions, where the cost is the number of black vertices.
These values are computed from the tables of the children.
At the root, the entry corresponding to colorings with no
monochromatic maximal clique gives the minimum cost of a
2-clique-coloring of $G$.

The conditions indexing the table describe the monochromatic
maximal cliques that occur in $G_X$.
At an intermediate node, we cannot restrict attention to valid
2-clique-colorings of $G_X$: a monochromatic maximal clique of
$G_X$ may become part of a bicolored maximal clique at an ancestor.
Instead, we classify colorings according to whether an entirely
white maximal clique exists and whether an entirely black maximal
clique exists.
These two conditions are encoded by a two-bit state vector,
which we call the \emph{type} of the coloring.

\begin{definition}
For a node $X$ and a black/white coloring $\chi_X$ of $G_X$,
define the \emph{type} $\tau_X(\chi_X)=(W_X(\chi_X), B_X(\chi_X))\in \{0,1\}^2$ of $\chi_X$, where 
$W_X(\chi_X)=1$ if and only if some maximal clique of $G_X$ is entirely white, 
and $B_X(\chi_X)=1$ if and only if some maximal clique of $G_X$ is entirely black.
By definition, $\tau_X(\chi_X)=(0,0)$ if and only if $\chi_X$
is a valid 2-clique-coloring of $G_X$.
\end{definition}

For each node $X$ and each type $\tau\in\{0,1\}^2$, the table entry
$\mathrm{DP}(X,\tau)$ is the minimum number of black vertices among
all colorings of $G_X$ having type $\tau$.
Formally, representing white by $0$ and black by $1$, we define
\[
\mathrm{DP}(X,\tau):=
\min\bigl\{\,|\chi_X^{-1}(1)|\bigm|
\chi_X:V(G_X)\to\{0,1\},\ \tau_X(\chi_X)=\tau\,\bigr\}.
\]
If no such coloring exists, we set $\mathrm{DP}(X,\tau)=+\infty$.
Thus, each node has exactly four table entries.
For the root $R$, we have $G_R=G$, so the desired optimum is
$\mathrm{DP}(R,(0,0))$.

All four types are retained at intermediate nodes.
In particular, type $(1,1)$ means that an entirely white maximal
clique and an entirely black maximal clique both exist; these are
necessarily different cliques.
The type records only the existence of such cliques and does not
require all vertices in a module to receive the same color.

\subsubsection{Transitions for the modular decomposition}

Using the types defined above, we now describe how to compute
$\mathrm{DP}(X,\tau)$ in a bottom-up traversal of the modular
decomposition tree. We begin with the initialization at the leaves
and then describe how to compute the table at each internal node
from the tables of its children.

\paragraph{Leaf}
Let $X$ be a leaf corresponding to a vertex $x$.
There are only two black/white colorings of $G_X$.
Since $\{x\}$ is its unique maximal clique, coloring $x$ white
gives type $(1,0)$ and cost $0$, whereas coloring it black
gives type $(0,1)$ and cost $1$.
We therefore initialize $\mathrm{DP}(X,(1,0))=0$ and $\mathrm{DP}(X,(0,1))=1.$ 
Neither of the other two types is realized by a coloring of $G_X$,
so their entries are set to $+\infty$, as prescribed by the
definition of $\mathrm{DP}$.
Keeping these entries allows the transitions at parent nodes
to be evaluated uniformly over all four types.

\paragraph{Parallel and series nodes}
The number $r$ of children at a parallel or series node need not
be bounded in terms of $\mw(G)$.
Thus, enumerating all $4^r$ tuples of child types would not give
the desired parameterized running time.
However, these nodes represent disjoint unions or complete joins,
so the parent type is obtained by componentwise OR or AND,
respectively.
This allows the child tables to be combined successively in
$O(r)$ time, as we show below.

\begin{lem}\label{lem:parallel-series}
Let $X$ be a parallel or series node with children $X_1,\ldots,X_r$.
For each $i\in[r]$, fix a coloring of $G_{X_i}$ with type
$\tau_i=(w_i,b_i)$.
Then the type of the combined coloring is
$\left(\bigvee_{i=1}^r w_i,\ \bigvee_{i=1}^r b_i\right)$
if $X$ is a parallel node, and
$\left(\bigwedge_{i=1}^r w_i,\ \bigwedge_{i=1}^r b_i\right)$
if $X$ is a series node.
\end{lem}

\begin{proof}
If $X$ is a parallel node, then $G_X$ is the disjoint union of its
children. Its maximal cliques are exactly the maximal cliques of
the children, so an entirely white maximal clique exists in $G_X$
if and only if one exists in at least one child.
If $X$ is a series node, then its quotient graph is complete and
has the unique maximal clique $[r]$.
By Lemma~\ref{lem:mw-substitution}, each maximal clique of $G_X$
is the union of one maximal clique from every child.
Thus, an entirely white maximal clique exists in $G_X$ if and
only if one exists in every child.
The same arguments apply to entirely black maximal cliques,
giving the stated formulas.
\end{proof}

Let $\odot$ denote componentwise OR for a parallel node and
componentwise AND for a series node.
By \Cref{lem:parallel-series}, we have
$\mathrm{DP}(X,\tau)=
\min\{\sum_{i=1}^r\mathrm{DP}(X_i,\tau_i)\mid \tau_1,\ldots,\tau_r\in\{0,1\}^2, \tau_1\odot\cdots\odot\tau_r=\tau\}.$
To compute this minimum efficiently, we use the following auxiliary
recurrence to combine the child tables one at a time.
Let $D_j(\tau)$ be the minimum total cost for the first $j$ children
subject to their combined type being $\tau$.
Set $D_1(\tau)=\mathrm{DP}(X_1,\tau)$ and, for $j=2,\ldots,r$,
compute
\[
D_j(\tau)=
\min_{\substack{\alpha,\beta\in\{0,1\}^2\\
                \alpha\odot\beta=\tau}}
\bigl(D_{j-1}(\alpha)+\mathrm{DP}(X_j,\beta)\bigr).
\]
By the associativity of $\odot$, these values satisfy
$\mathrm{DP}(X,\tau)=D_r(\tau)$.
Each step examines only $16$ pairs of types, so all four entries
at a node with $r$ children can be computed in $O(r)$ time.

\paragraph{Prime nodes}
Let $X$ be a prime node with children $X_1,\ldots,X_r$, and write
$H=H_X$. Here $r\le\mw(G)$, so enumerating all $4^r$ tuples
of child types already yields a transition whose running time
is single-exponential in modular-width.
However, by considering the parent types separately and
exploiting their defining conditions, we can reduce the time
needed to compute all four entries from $O(r4^r)$ to $O(r3^r)$.

For convenience, let
$c_i(w,b):=\mathrm{DP}(X_i,(w,b))$.
To determine the parent type from the child types, we use a table
recording which subsets of the quotient graph contain a maximal
clique.

For every $S\subseteq[r]$, define $F_H(S)=1$ if there exists
$C\in\mathcal C(H)$ with $C\subseteq S$, and set $F_H(S)=0$
otherwise.
Maximality here is with respect to $H$, not the induced subgraph
$H[S]$.
Note that $F_H$ is monotone: if $S\subseteq S'$, then
$F_H(S)\le F_H(S')$.

We precompute all values of $F_H$ using the subset-table approach
of Section~5.
First, set $A_H(S)=1$ if $S$ is a maximal clique of $H$, and
$A_H(S)=0$ otherwise.
Testing all subsets takes $O(r^2 2^r)$ time; during this step,
we also retain the list $\mathcal C(H)$ for use below.
Initialize $F_H\leftarrow A_H$ and, for $i=1,\ldots,r$, perform
the updates $F_H(S)\leftarrow F_H(S)\vee F_H(S\setminus\{i\})$ for every $S\subseteq[r]\text{ with }i\in S.$ 
These Boolean subset-zeta updates yield
$F_H(S)=\bigvee_{C\subseteq S}A_H(C)$, as required.
They take $O(r2^r)$ time and use $O(2^r)$ space.

For a tuple of child types
$\boldsymbol\tau=(\tau_1,\ldots,\tau_r)$ with $\tau_i=(w_i,b_i)$,
define $S_W(\boldsymbol\tau)=\{i\in[r]\mid w_i=1\}$ and $S_B(\boldsymbol\tau)=\{i\in[r]\mid b_i=1\}.$ 
These sets may overlap, since a child may have type $(1,1)$.
To express the parent type in terms of the child types, define
\begin{equation}\label{eq:mw-parent-type}
t_H(\boldsymbol\tau):=
\bigl(F_H(S_W(\boldsymbol\tau)),F_H(S_B(\boldsymbol\tau))\bigr).
\end{equation}
By \Cref{lem:mw-substitution}, combining child colorings of types
$\tau_1,\ldots,\tau_r$ yields a coloring of $G_X$ whose type is
$t_H(\boldsymbol\tau)$.
Indeed, an entirely white maximal clique exists in $G_X$
if and only if some maximal clique $C$ of $H$ can be filled
with entirely white maximal cliques from all the children
indexed by $C$.
This is equivalent to $C\subseteq S_W(\boldsymbol\tau)$.
The argument for black is symmetric.
Consequently, $\mathrm{DP}(X,\tau)=
\min\{
\sum_{i=1}^r c_i(w_i,b_i)\mid \boldsymbol\tau\in(\{0,1\}^2)^r, t_H(\boldsymbol\tau)=\tau\}.$
We evaluate this recurrence separately for the parent types,
rather than enumerating all $4^r$ tuples.

\smallskip
\noindent\emph{Type $(1,0)$.}
Coloring all vertices of $G_X$ white realizes type $(1,0)$
with cost zero. Since costs are nonnegative, we immediately obtain $\mathrm{DP}(X,(1,0))=0.$

\smallskip
\noindent\emph{Type $(0,0)$.}
For this entry, it suffices to consider the three child types $\mathcal T_0=\{(0,0),(1,0),(0,1)\}.$ 
To see this, consider any coloring of $G_X$ of type $(0,0)$.
If its restriction to a child $G_{X_i}$ has type $(1,1)$,
recolor every vertex of that child white.
This changes the child type from $(1,1)$ to $(1,0)$ and does
not increase the cost.
Moreover, $S_W$ is unchanged and $S_B$ only shrinks.
By the monotonicity of $F_H$ and
\eqref{eq:mw-parent-type}, the parent type remains $(0,0)$.
Repeating this operation removes all occurrences of child
type $(1,1)$ without increasing the cost.

It follows that
\begin{equation}\label{eq:mw-prime-zero}
\mathrm{DP}(X,(0,0))=
\min_{\substack{\boldsymbol\tau\in\mathcal T_0^r\\
                t_H(\boldsymbol\tau)=(0,0)}}
\sum_{i=1}^r c_i(w_i,b_i).
\end{equation}
We enumerate the $3^r$ tuples in $\mathcal T_0^r$.
For each tuple, we compute its cost and the sets $S_W,S_B$
in $O(r)$ time, and determine its parent type by two lookups
in $F_H$.
Thus, this entry can be computed in $O(r3^r)$ time.
The restriction to $\mathcal T_0$ applies only to this computation;
the DP table still maintains all four types.

\smallskip
\noindent\emph{Types $(0,1)$ and $(1,1)$.}
We compute these two entries by fixing a maximal clique of $H$
that witnesses the existence of an entirely black maximal clique
in $G_X$.

Fix $C\in\mathcal C(H)$ and $W\subseteq[r]$, where $W$ specifies
exactly which children have white bit $1$.
Put $w_i=1$ for $i\in W$ and $w_i=0$ otherwise.
To ensure that $C$ witnesses an entirely black maximal clique,
we require $b_i=1$ for every $i\in C$.
For each $i\notin C$, either value of $b_i$ is allowed, and
we choose the one of smaller cost.
The minimum cost subject to these requirements is therefore $L(C,W)=
\sum_{i\in C}c_i(w_i,1)
+
\sum_{i\notin C}\min_{b\in\{0,1\}}c_i(w_i,b).$ 
Every finite value $L(C,W)$ is realized by a coloring of $G_X$
of type $(F_H(W),1)$.
Indeed, the white bits are fixed by $W$, while the condition
$b_i=1$ for every $i\in C$ guarantees that
$F_H(S_B)=1$.

Conversely, consider any coloring of $G_X$ of type $(\alpha,1)$,
where $\alpha\in\{0,1\}$.
Let $W=S_W$ for its tuple of child types.
Since its black bit is $1$, there exists
$C\in\mathcal C(H)$ with $C\subseteq S_B$.
The restrictions defining $L(C,W)$ are therefore satisfied
by this coloring, so $L(C,W)$ is no larger than its cost.
Together, these two observations give
\begin{equation}\label{eq:mw-prime-black}
\mathrm{DP}(X,(\alpha,1))=
\min_{\substack{C\in\mathcal C(H),\ W\subseteq[r]\\
                F_H(W)=\alpha}}
L(C,W),
\qquad \alpha\in\{0,1\}.
\end{equation}
As usual, a minimum over an empty set is $+\infty$.

We evaluate \eqref{eq:mw-prime-black} for both values of $\alpha$
by enumerating all pairs $(C,W)$.
For each pair, computing $L(C,W)$ takes $O(r)$ time, and
$F_H(W)$ determines which of the two entries to update.
Since an $r$-vertex graph has at most $3^{r/3}$ maximal cliques,
the total time for these two entries is
$O\bigl(r\,2^r|\mathcal C(H)|\bigr)
=
O\bigl(r(2\sqrt[3]{3})^r\bigr)
=
O(r3^r),$
where the last equality follows from $2\sqrt[3]{3}<3$.
The list $\mathcal C(H)$ is obtained during preprocessing and
is reused throughout this computation.

Combining the three cases with preprocessing, all four entries
at a prime node can be computed in
$O\bigl(r^2 2^r+r3^r+r\,2^r3^{r/3}\bigr)
=
O(r3^r)$
time.
The tuples and the pairs $(C,W)$ are processed one at a time,
so the working space remains $O^*(2^r)$.

\subsubsection{Root condition and correctness}

Let $R$ be the root of the modular decomposition tree.
Since $G_R=G$, the optimum is $\mathrm{DP}(R,(0,0))$, with
$+\infty$ indicating that no 2-clique-coloring exists.
The decision instance is accepted exactly when this value is
at most the input bound $k$.

\begin{lem}\label{lem:mw-dp-correctness}
For every node $X$ and every type $\tau\in\{0,1\}^2$, the algorithm
computes $\mathrm{DP}(X,\tau)$ correctly.
\end{lem}

\begin{proof}
We proceed by induction on the modular decomposition tree.
The leaf entries are correct by construction.
At an internal node, the parent type depends only on the child
types, by Lemma~\ref{lem:parallel-series} and
\eqref{eq:mw-parent-type}, and costs add over the disjoint child
vertex sets.
Thus, for each tuple of child types, independently optimal child
colorings can be combined without changing the parent type.
The recurrences therefore give the correct optima, and the
evaluation procedures above compute these minima exactly,
including the reduced enumeration at prime nodes.
\end{proof}

\subsubsection{Complexity}

Let $n=|V(G)|$ and $p=\mw(G)$.
As shown above, a prime node with $r$ children takes $O(r3^r)$
time, including preprocessing, where $r\le p$.
Parallel and series nodes take $O(r)$ time, and leaves take
constant time.
Since the decomposition tree has $n$ leaves and no unary internal
nodes, the sum of the numbers of children over all internal nodes
is $O(n)$.
Hence the dynamic program takes $O(n3^p)$ time.
Including the polynomial-time construction of the modular
decomposition and its quotient graphs, the overall running time
is $O^*(3^p)$.

Each node stores only four optimum values.
The temporary tables and maximal-clique list at a prime node
use $O(2^r)$ space and can be discarded after that node is processed.
Thus, the dynamic program uses $O(n+2^p)$ space, in addition to
polynomial storage for the input and its decomposition.

An optimal coloring can be recovered by retaining the minimizing
choices for each finite entry, including those in the successive
combinations at parallel and series nodes.
These records require $O(r)$ space at a node with $r$ children,
and hence $O(n)$ space over the whole tree.
Backtracking from root type $(0,0)$ reconstructs an optimal
coloring in $O(n)$ additional time.

We obtain the following result.

\begin{thm}\label{thm:fpt-mw}
\MCBC can be solved in $O^*(3^{\mw(G)})$ time and
$O^*(2^{\mw(G)})$ space.
An optimal coloring can be constructed within the same bounds,
and a modular decomposition need not be supplied as part of
the input.
\end{thm}

\section*{Declaration of generative AI and AI-assisted technologies in the manuscript preparation process}

During the preparation of this work, the authors used GPT-6,
GPT-6 Pro, GPT-6.1 Sol, and GPT-5.6 Sol to assist with drafting
and revising the manuscript, translating text into English,
checking mathematical proofs, identifying and correcting errors,
and editing source code.
After using these tools, the authors reviewed and edited the
content as needed and take full responsibility for the content
of the published article.

\bibliographystyle{elsarticle-harv}
\bibliography{main}

\end{document}